\documentclass[%
 reprint,
 amsmath,amssymb,
 aps,
]{revtex4-2}

\usepackage{graphicx}
\usepackage{dcolumn}
\usepackage{bm}
\usepackage{orcidlink} 
\usepackage{mathrsfs} 

\begin{document}
\preprint{gEUDcurve}

\title{Geometry of the gEUD Curve: A Rigorous Mathematical Framework for Transport, Bending, and Dose Leverage}

\author{Yusuke Anetai\orcidlink{0000-0002-2284-7582}{$^{1, 2, *}$}  \thanks{E-mail: anetai.yus@kmu.ac.jp}}
 \affiliation{
 {$^{1}$Department of Radiology, Kansai Medical University, Osaka, Japan.}  \\
 {$^{2}$Division of Radiation Oncology, Kansai Medical University Hospital, Osaka, Japan.} 
 }

\begin{abstract}
Changes in dose distributions during radiotherapy treatment planning optimization can be characterized by the generalized equivalent uniform dose (gEUD) as a state function, whose evolution is represented by the displacement and deformation of a smooth, monotonically increasing gEUD curve. These changes arise from prescribed dose constraints and can be interpreted within a mechanical framework describing the geometric response of the curve. In the original study, curve displacement was modeled through an analogy with geodesic deviation, whereas curve deformation was interpreted in terms of bending moments in structural mechanics. Here, we develop a more rigorous mathematical formulation that integrates these two perspectives. We introduce a curvature operator in which the connection coefficients derived from curve transport explicitly account for geometric contributions to the deformation response. The corresponding formal adjoint operator is then constructed to characterize the mechanical response of the gEUD curve, including its dependence on geometric variations and boundary conditions. The resulting operator equation yields a nonlocal effective geometric moment arm and separates the displacement response into curvature-preserving and bending-induced deformation modes. In particular, the geometric tilting mode arises from the null space of the curvature operator, providing a mathematical mechanism for the counteracting displacement underlying the dose leverage effect. Numerical evaluation using radiotherapy optimization results supports this interpretation by revealing distinct weighting-point-dependent deformation characteristics. These findings establish that the geometric mechanism of dose leverage follows from the variational structure of the gEUD curve, extending its previous mechanical interpretation beyond a qualitative analogy.
\end{abstract}


\maketitle

\section{\label{sec:level1} Introduction \protect }

The generalized equivalent uniform dose (gEUD) serves as a function characterizing the state of a given dose distribution, and the gEUD curve provides a geometrically interpretable representation of its complex dose–volume characteristics (Fig. 1). As the gEUD is fundamentally a generalized mean defined with respect to a normalized probability distribution, this mathematical framework is not restricted to dose distributions but is broadly applicable to distributions of positive-valued quantities (Appendix A).
Optimization-induced changes in a dose distribution can be described in terms of the geometric transport and deformation of the corresponding gEUD curve \cite{anetai2026}. When the gEUD associated with a prescribed value of $a$ is optimized, the resulting dose leverage effect can be interpreted through a mechanical analogy involving the interplay between optimization loads and structural reactions. The resulting response reflects not only the optimization priority weights but also the intrinsic geometric constraints of the curve and the position-dependent resistance to force transmission along it.

The original study focused primarily on developing a practical optimization strategy by qualitatively characterizing how the location of an optimization weight along the $a$-axis influences the resulting response \cite{anetai2026, anetai2023}. To this end, geometric and mechanical analogies inspired by geodesic deviation and structural mechanics were adopted rather than a rigorous dynamical formulation. Moreover, \emph{Appendix A} introduced a geometric transport framework connecting points on the reference gEUD curve to their counterparts on the deformed curve. By imposing a parallel transport condition on the associated deviation field, the explicit time dependence of the deformation process was effectively suppressed, yielding a geometric resistance measure, $\xi$. \emph{Appendix B}  then incorporated this measure into an Euler–Bernoulli beam analogy through an effective stiffness factor, $\eta_\xi$, more precisely interpreted as a local correction factor for the bending rigidity. Its correspondence with the actual optimization response, quantified by $\Delta\mathrm{gEUD}$, was subsequently examined in \emph{Appendix D} . Approximating the geometric contribution to the effective stiffness in terms of representative curvature and mean slope provided a tractable description of the optimization response and facilitated its empirical evaluation. Together, these analogies established a geometric basis for understanding gEUD curve deformation and developing practical optimization strategies.

Despite these findings, in the original paper \cite{anetai2026}, the mathematical connection between the geometric transport framework in \emph{Appendix A} and the mechanical model in \emph{Appendix B} remained incompletely understood, as did the underlying optimization dynamics and the mathematical interpretation of $\eta_\xi$ as a geometric cost or an effective bending rigidity factor.

The present study seeks to establish a rigorous mathematical foundation for these analogies by integrating the differential geometry of the gEUD curve with a variational formulation of its mechanical response. Specifically, we examine the geometric transport structure, the associated deviation field, and their relationship to curve deformation. By establishing an exact correspondence between the vertical displacement of the gEUD curve and the optimization-induced change in gEUD, we investigate the conditions under which the geometric deformation response can quantitatively characterize the effects of optimization. Through this framework, we aim to elucidate the mathematical mechanisms underlying the dose leverage effect.

\begin{figure}
	\centering
	\includegraphics[width=0.95\columnwidth]{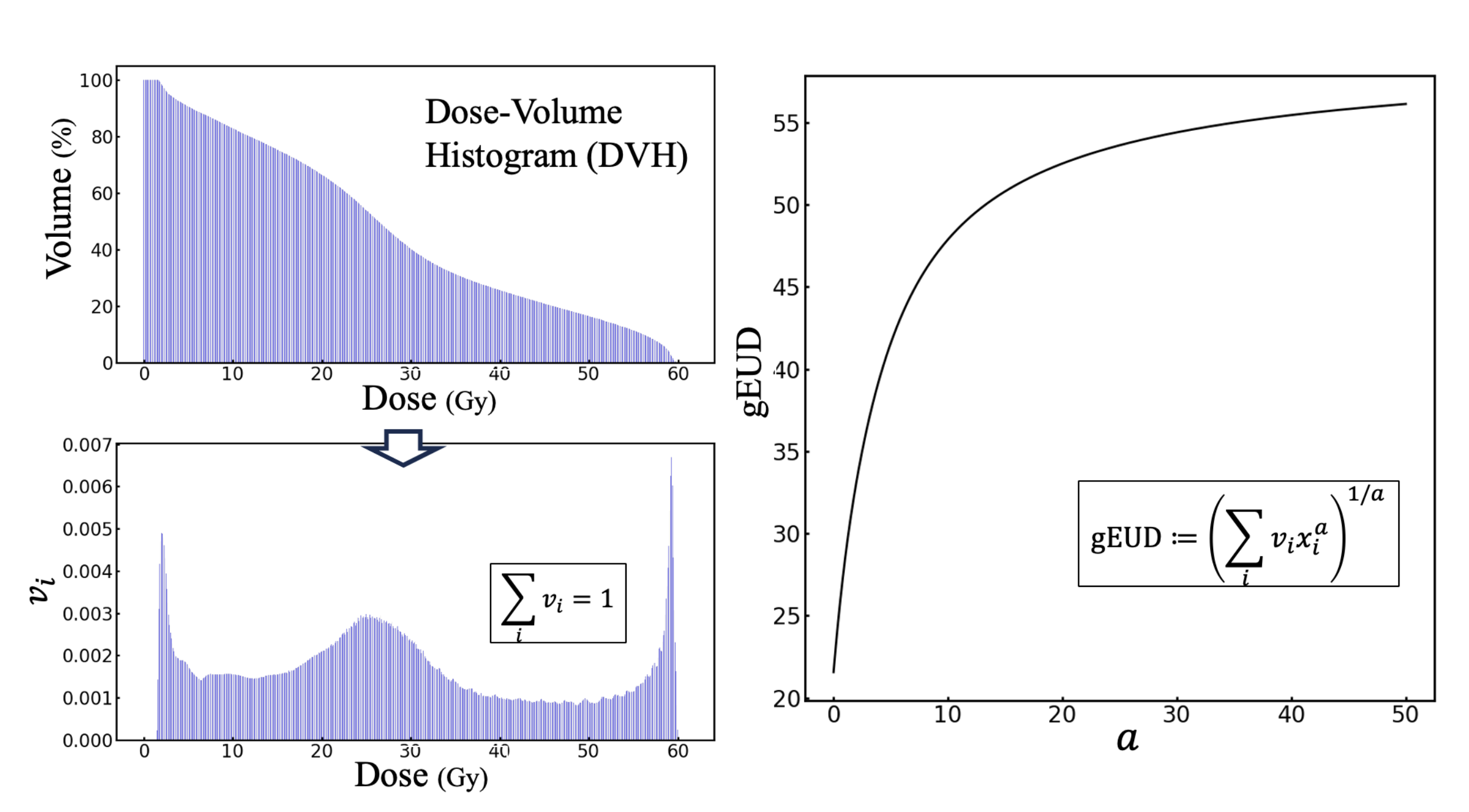}
	\caption{From the dose–volume histogram (DVH) of a given object, the differential volume associated with each dose bin is determined and normalized such that the sum of the fractional volumes $v_i$ equals unity. The gEUD values evaluated over the parameter $a$ form a continuous and smooth curve. The mathematical structure of this curve arises from the underlying probability distribution ${v_i}$ and the properties of the weighted generalized mean and is therefore not restricted to dose–volume relationships. More generally, an analogous state curve can be constructed from any discrete distribution of strictly positive quantities with normalized nonnegative weights. The fundamental geometric characteristics of the gEUD curve are presented in Appendix A.}
	\label{fig:wide}
\end{figure}

\section{\label{sec:level1} Theory \protect}
\renewcommand{\theequation}{1.\arabic{equation}}
\setcounter{equation}{0}
\subsection{\label{sec:level2} gEUD curve and its parallel transport}
Let the original dose distribution be represented by a set of positive dose values $X = \{x_1,  x_2, ..., x_n \}, (x_i > 0)$. The corresponding gEUD curve as weighted generalized mean is defined as follows:
\begin{equation}
\Omega (a):= \left( \sum_{i} v_i {x_i}^a \right) ^{1/a}
\label{eq:1.1}.
\end{equation}
The gEUD curve is naturally associated with a one-dimensional statistical manifold induced by an exponential family of dose-weighted probability distributions. For details of its characteristic quantities and geometric properties, the reader is referred to Appendix A of the present study.
Let $\Omega_0(a)$ and $\Omega_1(a)$ denote the gEUD curves obtained before and after optimization, respectively, and define the actual optimization response as $\Delta\mathrm{gEUD}(a):=\Omega_1(a)-\Omega_0(a)$. In this chapter, the optimization time $\tau$ is treated not as physical time but as an auxiliary parameter that connects the initial and final optimization states. Consider a planar domain $M\subset\mathbb{R}^2$ equipped with the Euclidean line element $ds^2=da^2+d\Omega^2$. We then introduce an auxiliary orthogonal coordinate system $(p,q)$ endowed with the metric tensor specified below, corresponding to Eq. (A2) in the Appendix of the original study \cite{anetai2026}.
\begin{equation}
g_{ij}(p,q) = 
	{\begin{pmatrix} \partial_p a  && 0 \\ 0 && \partial_q \Omega \end{pmatrix}}^{\top}
	{\begin{pmatrix} 1  && 0 \\ 0 && 1  \end{pmatrix}}
	{\begin{pmatrix} \partial_p a  && 0 \\ 0 && \partial_q \Omega \end{pmatrix}}
\label{eq:1.2},
\end{equation}
At this stage, $p$ is introduced as a general curvilinear coordinate chosen for computational convenience in describing the displacement of the curve, while the metric is constructed such that the $q$-coordinate direction is orthogonal to the $p$-coordinate direction. Now, we define the coordinate transformation as follows:
\begin{equation}
\Phi(p) := \frac{da}{dp}, \, \Psi(q) := \frac{d\Omega}{dq}
\label{eq:1.3},
\end{equation}
The corresponding line element $ds$ and connection coefficients $\Gamma^{i}_{jk}$ are obtained as follows:
\begin{equation}
	\begin{split}
		ds^2 &= {\Phi(p)}^2 {dp}^2 +  {\Psi(q)}^2 {dq}^2, \\
		\Gamma^{p}_{pp} &= \partial_p \log \Phi, \,  \Gamma^{q}_{qq} = \partial_q \log \Psi,
	\end{split}
\label{eq:1.4}
\end{equation}
As is evident from the definition in Eq. (1.3), the coordinate transformation is locally invertible, allowing the metric to be transformed back into its Euclidean form. 
\begin{equation}
\int \Phi dp = a, \; \int \Psi dq = \Omega
\label{eq:1.5}
\end{equation}
Consequently, the Riemann curvature tensor in the auxiliary $(p,q)$ coordinate system vanishes, $R^{i}_{jkl}=0$. It should be emphasized that the original study specifically adopted this two-dimensional coordinate construction, and that the vanishing Riemann curvature is not a general property of two-dimensional Riemannian manifolds, for which $R^{i}_{jkl}$ may be nonzero. Here, we define the geometric quantities characterizing the gEUD curve–namely, the slope (gradient), arc length factor, and curvature–as follows:
\begin{equation}
\beta := \frac{\partial \Omega}{\partial a}, \; \; s: = \sqrt{1+\beta^2}, \;  \kappa:= \frac{\partial_a \beta}{s^3}, 
\label{eq:1.6}
\end{equation}
From these definitions, we obtain the following relation:
\begin{equation}
p(a) := \int_{a_0}^{a} s(\hat{a}) d\hat{a}
\label{eq:1.7}
\end{equation}
Here, $a_0$ is an arbitrary constant specifying the origin of the coordinate system. Now, $p$ is not strictly an arc-length parameter but rather an auxiliary coordinate defined in the $(p,q)$ coordinate system such that its magnitude corresponds to the arc length of the gEUD curve. A rigorous treatment based on the true arc-length parameter is presented in a subsequent section. Although this expression corresponds to the definition given in Eq. (A1) of the original study \cite{anetai2026}, we reformulate it here to account for its potential divergence in the limit as the parameter approaches infinity. 

Consistent with the preceding formulation, we can choose $q=\Omega$ as the auxiliary coordinate, yielding the corresponding connection coefficients as follows:
\begin{equation}
g_{ij}(p,q) = \begin{pmatrix} s^{-2} && 0 \\ 0 && 1\end{pmatrix}, \; \Gamma^{p}_{pp} = \frac{1}{\Phi} \left( \frac{d\Phi}{dp}\right) = -\kappa \beta
\label{eq:1.8}
\end{equation}
We now introduce a transport deviation vector $\bm{\xi}$, with components $\xi^p$ and $\xi^q$ in the auxiliary coordinate system $(p,q)$, to describe the displacement between the curves. We assume that this deviation vector is parallel transported along the prescribed trajectory \cite{gangbo1996}. Accordingly,
\begin{equation}
\frac{\mathcal{D} \xi^p}{\mathcal{D} \tau} := \frac{d \xi^p}{d \tau} + \Gamma^{p}_{pp}\left( \frac{dp}{d\tau} \right) \xi^p = 0.
\label{eq:1.9}
\end{equation}
Under the conditions specified in Eq. (1.9), the following relation holds exactly:
\begin{equation}
\frac{1}{\xi^p} \left( \frac{d \xi^p}{d \tau} \right) = \kappa \beta \left( \frac{dp}{d\tau} \right)
\label{eq:1.10}
\end{equation}
Furthermore, integrating both sides of the equation yields the following expression, which admits a geometric interpretation. Here, $\xi_0$ denotes the initial deviation at the lower integration limit $\tau=\tau_0$.
\begin{equation}
\xi^p = \xi^{p}_{0} \exp \left( \int_{p_0}^{p} \kappa \beta d\hat{p} \right)
\label{eq:1.11},
\end{equation}
where we impose the initial condition, $p(\tau_0) = p_0$.
\begin{equation}
\kappa \beta = \frac{d}{dp} \log s .
\label{eq:1.12}
\end{equation}
Expanding Eq. (1.11), we obtain the following relation:
\begin{equation}
\xi^p = \xi^p_{0} \left( \frac{s(p)}{s(p_0)} \right) .
\label{eq:1.13}
\end{equation}
This equation shows that the transport law governing the deviation component $\xi^p$, determined by the local slope of the gEUD curve associated with the coordinate $p$, preserves the relationship between the initial deviation and the arc-length factor. Given a prescribed pointwise correspondence between the reference and deformed curves, parallel transport provides a consistent geometric identification of vector components along the associated trajectories.

By metric compatibility, $\nabla g=0$, and the decomposition of the deviation vector as $\xi^{i} \partial_{i} = \xi^p \partial_p + \xi^q \partial_q$, the squared norm of the deviation vector is preserved under parallel transport from Eq. (1.9), yielding:
\begin{equation}
	\begin{split}
		{\lVert  \bm{\xi} \rVert}^2 &:= \left| \xi^p g_{pp} \xi^p + \xi^q g_{qq} \xi^q \right| \\
		&= \frac{1}{s^2} |\xi^p|^2 + |\xi^q|^2 \\
		&= \frac{|\xi^p_{0}|^2}{s^2(p_0)} + |\xi^q_{0}|^2 = \mathrm{const}.
	\end{split}
\label{eq:1.14}
\end{equation}
Since the norm of the deviation vector is preserved under parallel transport, the following relation holds:
\begin{equation}
{\lVert \bm{\xi} \rVert}= const. \implies  \frac{d}{d \tau} {\lVert \bm{\xi} \rVert}^2 = 0.
\label{eq:1.15}
\end{equation}
Therefore,
\begin{equation}
	\begin{split}
		\frac{d}{d \tau} {\lVert \bm{\xi} \rVert}^2 = & 2\Phi \left( \frac{dp}{d \tau} \right) \left( \frac{d \Phi}{dp} \right) {(\xi^p)}^2 \\
		&+ 2 {\Phi}^2 \xi^p \left( \frac{d \xi^p}{d \tau} \right) + 2 \xi^q \left( \frac{d \xi^q}{d \tau} \right) = 0.
	\end{split}
\end{equation}
\label{eq:1.16}
Here, taking the $p$-components of the covariant acceleration, $A^p$, and covariant jerk, $J^p$, we obtain
\begin{equation}
	A^p = \left( \frac{d^2 p}{d \tau^2} \right) + \Gamma^p_{pp} \left( \frac{d p}{d \tau} \right)^2,
\label{eq:1.17}
\end{equation}
\begin{equation}
	\begin{split}
	J^p = \left( \frac{d^3 p}{d \tau^3} \right) &+ 3\Gamma^p_{pp} \left( \frac{d p}{d \tau} \right)  \left( \frac{d^2 p}{d \tau^2} \right) \\
	&+  \left( \partial_p \Gamma^p_{pp} + \Gamma^p_{pp}\Gamma^p_{pp} \right) \left( \frac{d p}{d \tau} \right)^3 .
	\end{split}
\label{eq:1.18}
\end{equation}
Here, we reparameterize the deformation process such that the transport rate along the $p$-coordinate direction remains constant. Although the original study introduced $\Lambda$ as an integration constant, we explicitly impose the condition $\Lambda=dp/d\tau=\mathrm{const.}$ in the present formulation. Under this assumption, we obtain
\begin{equation}
A^p = \Gamma {\Lambda}^2, \; J^p = \left( \partial_p \Gamma + \Gamma^2 \right) {\Lambda}^3
\label{eq:1.19}
\end{equation}
where, $\Gamma := \Gamma^p_{pp} = -\kappa \beta$. In other words, by reparameterizing the auxiliary evolution parameter $\tau$ according to the geometry of the curve such that the coordinate transport rate $(dp/d\tau=\Lambda)$ remains constant, geometric correction terms arise in the coordinate expressions for the acceleration and jerk. This condition does not imply that the optimization process evolves at a constant physical rate. Rather, it represents a reparameterization of the auxiliary parameter $\tau$ between the initial and final states, allowing the family of curves to be traversed in a prescribed order independently of physical time.

The scaling associated with $\Lambda$ is parameterization-dependent and does not, by itself, represent an additional intrinsic contribution to the acceleration or jerk. Nevertheless, because the auxiliary coordinate system $(p,q)$ is constructed with $q=\Omega$, the geometric effects associated with the $p$-coordinate direction are also reflected in the evolution of the gEUD coordinate $\Omega$. 

Under this condition, the deviation $\xi^p$ is given by Eq. (1.10) as follows:
\begin{equation}
\xi^p_{\Lambda} = \xi^p_0 \exp \left( \int_{0}^{\tau} \Lambda \kappa \beta \, d \tau \right)
\label{eq:1.20}
\end{equation}
This result is consistent with the corresponding expression in the original study.

\begin{figure}
	\centering
	\includegraphics[width=0.95\columnwidth]{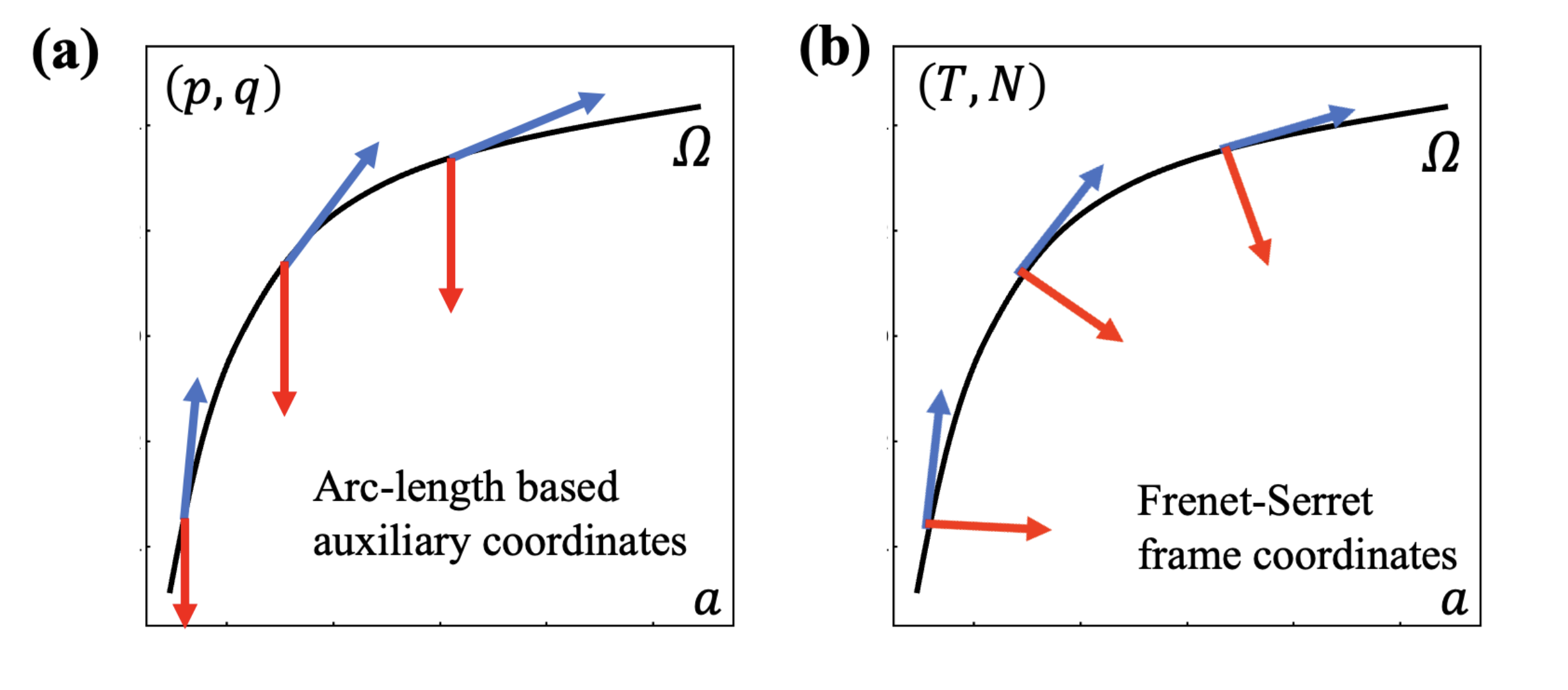}
	\caption{(a) Arc-length-based auxiliary coordinate system $(p,q)$. (b) Local coordinate system defined by the Frenet–Serret frame.}
	\label{fig:wide}
\end{figure}

\renewcommand{\theequation}{2.\arabic{equation}}
\setcounter{equation}{0}
\subsection{\label{sec:level2} gEUD curve transport with evolving metric tensor}
We define a time-dependent family of gEUD curves as follows:
\begin{equation}
\bm{\gamma} := \gamma(a, \tau) = \left( a, \Omega(a,\tau) \right)^{\top}
\label{eq:2.1}
\end{equation}
Accordingly, the geometric quantities characterizing the curve also evolve with the parameter $\tau$. 
\begin{equation}
	\begin{split}
		\beta(a, \tau) &= \partial_a \Omega, \\
		s(a, \tau) &= \sqrt{1 + \beta^2}, \\
		\kappa(a, \tau) &= \frac{ \partial_a \beta}{s^3}
	\end{split}
\label{eq:2.2}
\end{equation}
We define the parameters corresponding to velocity, angular velocity, and the tangent angle as follows:
\begin{equation}
	\begin{split}
		v(a, \tau) &:= \partial_\tau \Omega = \dot{\Omega}, \\
		\theta(a, \tau) &:= \arctan \beta, \\
		\omega(a, \tau) &:=  \partial_\tau \theta = \dot{\theta}
	\end{split}
\label{eq:2.3}
\end{equation}
In the Frenet–Serret framework, we define the unit tangent and unit normal vectors as follows:
\begin{equation}
	\bm{T} := \frac{1}{s} {\begin{pmatrix} 1 \\  \beta \end{pmatrix}}, \;
	\bm{N} :=  \frac{1}{s} {\begin{pmatrix} -\beta \\ 1 \end{pmatrix}}.
\label{eq:2.4}
\end{equation}
Their derivatives are then given by:
\begin{equation}
	\frac{\partial}{\partial p} {\begin{pmatrix} \bm{T} \\  \bm{N} \end{pmatrix}}
	= {\begin{pmatrix} 0  && \kappa \\  -\kappa && 0  \end{pmatrix}} {\begin{pmatrix} \bm{T} \\  \bm{N} \end{pmatrix}},
\label{eq:2.5}
\end{equation}
\begin{equation}
	\frac{\partial}{\partial \tau} {\begin{pmatrix} \bm{T} \\  \bm{N} \end{pmatrix}}
	= {\begin{pmatrix} 0  && \omega \\  -\omega && 0  \end{pmatrix}} {\begin{pmatrix} \bm{T} \\  \bm{N} \end{pmatrix}}.
\label{eq:2.6}
\end{equation}
Therefore, the velocity and angular velocity are expressed as follows:
\begin{equation}
	\bm{V}:= \frac{\partial}{\partial_\tau} \bm{\gamma} = {\begin{pmatrix} 0 \\  v \end{pmatrix}},
\label{eq:2.7}
\end{equation}
\begin{equation}
\omega(a,\tau) = \frac{\partial_\tau \beta}{1+\beta^2} = \frac{\partial_a v}{s^2}
\label{eq:2.8}
\end{equation}
Consequently, the evolution along the temporal and spatial directions becomes coupled, as expressed below. This coupling arises because the $a$-coordinate remains fixed with respect to the evolution parameter $\tau$, whereas the auxiliary coordinate $p$ is allowed to evolve with $\tau$.
\begin{equation}
\partial_\tau(s \kappa) = \partial_a \omega
\label{eq:2.9}
\end{equation}
Rearranging the left-hand side of this equation yields the following expression for the rate of change of curvature:
\begin{equation}
	\begin{split}
		\partial_\tau \kappa &= \frac{\partial_a \omega}{s} - \kappa \frac{\beta \partial_a v}{s^2} \\
		&= \frac{1}{s^3} \left( {\partial_a^2} v \right) - \frac{3\kappa \beta}{s^2} \left( {\partial_a}v \right)
	\end{split}
\label{eq:2.10}
\end{equation}
Thus, we have demonstrated that the temporal evolution of the gEUD curve depends not only on the optimization rate but also on the local slope and curvature of the evolving curve. Importantly, this expression represents a geometric relation governing the evolution of the family of curves, rather than an equation of motion. 

Although $p$ coincides numerically with the arc-length parameter when restricted to the reference curve, its extension as an ambient coordinate in the auxiliary $(p,q)$ system should be distinguished from the intrinsic arc-length direction of the curve (Fig. 2). Therefore,
\begin{equation}
\bm{T} = \partial_p + (\beta/s) \partial_q.
\label{eq:2.11}
\end{equation}

Imposing the curvature-preservation condition $\partial_\tau \kappa = 0$ with respect to $a$ and solving explicitly for the velocity, we obtain:
\begin{equation}
v(a,\tau) = C_0(\tau) + C_1(\tau)\int_{a_0}^{a} s^3 (\hat{a}, \tau) d \hat{a}.
\label{eq:2.12}
\end{equation}
Here, $C_0$ and $C_1$ are integration constants with respect to $a$, representing uniform vertical translation and spatially nonuniform deformation, respectively. This result indicates that a nonzero deformation velocity field can exist without inducing any change in curvature.

Next, we consider the decomposition of the deviation vector into its tangential and normal components with respect to the evolving curve.
\begin{equation}
\bm{\xi} := \xi_T (a,\tau) {\bm{T}} +  \xi_N (a,\tau) {\bm{N}} 
\label{eq:2.13}
\end{equation}
We impose the Levi–Civita parallel transport condition on the deviation vector $\bm{\xi}$, with its initial orientation aligned with the tangent direction of the curve family $\bm{\gamma}$. Using the vector $\bm{V}$ defined in Eq. (2.7), we obtain:
\begin{equation}
\nabla_{\bm{V}} \bm{\xi} = \bm{0}
\label{eq:2.14}
\end{equation}
Using Equations (2.4) and (2.6),
\begin{equation}
(\partial_\tau \xi_T - \omega \xi_N) \bm{T} + (\partial_\tau \xi_N + \omega \xi_T) \bm{N} = \bm{0}. 
\label{eq:2.15}
\end{equation}
Therefore, the following relations hold:
\begin{equation}
	\frac{\partial}{\partial \tau} {\begin{pmatrix} \xi_T \\  \xi_N \end{pmatrix}}
	= {\begin{pmatrix} 0  && \omega \\  -\omega && 0  \end{pmatrix}} {\begin{pmatrix} \xi_T \\  \xi_N  \end{pmatrix}},
\label{eq:2.16}
\end{equation}
\begin{equation}
	\begin{split}
		\partial_\tau (\xi_T^2 + \xi_N^2) &= 2\xi_T (\partial_\tau \xi_T) + 2\xi_N (\partial_\tau \xi_N)  \\
		&= 2\xi_T (\omega \xi_N) - 2\xi_N  (\omega \xi_T) = 0. 
	\end{split}
\label{eq:2.17}
\end{equation}
The norm of the deviation vector then satisfies the following relation:
\begin{equation}
	{\lVert \bm{\xi} \rVert}^2 = (\xi_T^2 + \xi_N^2) = \left( c(a) \right)^2
\label{eq:2.18}
\end{equation}
Here, $c(a)$ is independent of the evolution parameter $\tau$. Although the norm of the deviation vector is preserved along the $\tau$-parameterized trajectory, its tangential and normal projections may vary while maintaining a constant magnitude. Such variations represent a rotation of the deviation vector relative to the local Frenet–Serret frame.

Let the gEUD curves before and after optimization be denoted by $\bm{\gamma}_0(a)=\left( a,\Omega_0(a) \right)^{\top}$ and $\bm{\gamma}_1(a)=\left( a,\Omega_1(a) \right)^{\top}$, respectively. Then, the actual deviation $\delta \bm{\gamma}$ is expressed as:
\begin{equation}
	\begin{split}
	\delta \bm{\gamma}(a) &:= \bm{\gamma}_1 (a) - \bm{\gamma}_0 (a) \\
	&= (0, \Omega_1 - \Omega_0)^{\top}.
	\end{split}
\label{eq:2.19}
\end{equation}
Similarly, decomposing the deviation vector into its tangential and normal components yields:
\begin{equation}
	\delta \gamma_T = \frac{\beta_0}{s_0} \Delta \Omega, \;
	\delta \gamma_N = \frac{1}{s_0} \Delta \Omega. 
\label{eq:2.20}
\end{equation}
where, $\Delta \Omega = \Delta \mathrm{gEUD}$, and $\beta_0$ and $s_0$ denote the slope and arc-length factor, respectively, of the reference curve at the initial evolution parameter $\tau=\tau_0$, which serves as the starting point for the formulation in Eq. (2.13).
In this section, we have shown that pure translation and rotation of the curve preserve the norm of the deviation vector relative to the reference curve. We have also confirmed that these transformations do not involve any bending deformation of the curve.

\begin{figure}
	\centering
	\includegraphics[width=0.95\columnwidth]{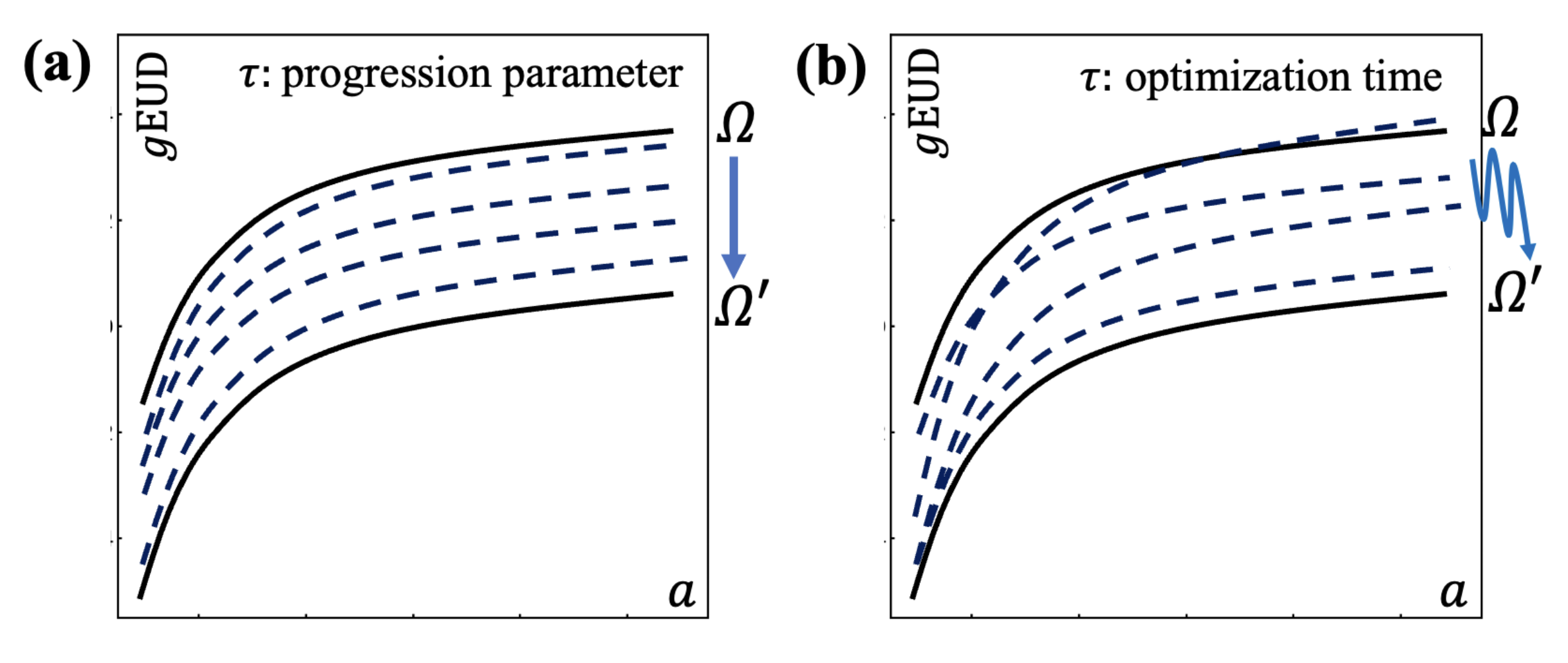}
	\caption{(a) Case in which $\tau$ is treated as an auxiliary progression parameter. 
	The transition from the reference curve $\Omega$ to the observed curve $\Omega'$ is reconstructed by selecting and smoothly connecting intermediate curves from the family of admissible gEUD curves.  
	(b) Case in which $\tau$ directly represents the actual optimization time.
	The reference curve undergoes successive deformations throughout the optimization process while preserving the fundamental geometric properties of the gEUD curve.}
	\label{fig:wide}
\end{figure}

\renewcommand{\theequation}{3.\arabic{equation}}
\setcounter{equation}{0}
\subsection{\label{sec:level2} Non-parallel transport and deformation of the gEUD curves}
We have shown that the norm of the deviation vector between members of the curve family is preserved under parallel transport. In general, however, driving forces may induce departures from parallel transport, thereby violating the parallel transport condition.

If the deformation of the curve induced by optimization is regarded as an additional contribution to parallel transport, Eq. (1.9) can be extended by introducing a driving term on its right-hand side, as follows:
\begin{equation}
	\frac{\mathcal{D} \xi^i}{\mathcal{D} \tau} := \frac{d \xi^i}{d \tau} + \Gamma^{i}_{jk} \xi^j \left( \frac{dx^k}{d\tau} \right) = F^i
\label{eq:3.1}
\end{equation}
We decompose the driving term into its components in the auxiliary coordinate system $(p,q)$ as follows:
\begin{equation}
	\begin{split}
		F^p &= \frac{d \xi^p}{d \tau} - \kappa \beta \left( \frac{dp}{d \tau} \right) \xi^p, \\
		F^q &= \frac{d \xi^q}{d \tau} = F^q .
	\end{split}
\label{eq:3.2}
\end{equation}
Here, we consider the following relations:
\begin{equation}
	\frac{d}{d\tau} \log s = (\partial_p \log s) \left( \frac{dp}{d\tau} \right) + \partial_\tau \log s\|_p,
\label{eq:3.3}
\end{equation}
\begin{equation}
	\frac{d}{d\tau} \log |\xi^p| = \beta \kappa \left( \frac{dp}{d\tau} \right) + \frac{F^p}{\xi^p}.
\label{eq:3.4}
\end{equation}
Since the auxiliary coordinate $q$ is identified with $\Omega$, we define the transport deviation ratio in terms of the deviation component along the $p$-direction, which is assumed to contribute predominantly to the bending deformation of the curve:
\begin{equation}
	\eta := \frac{|\xi^p|}{s}.
\label{eq:3.5}
\end{equation}
Therefore,
\begin{equation}
	\begin{split}
	\frac{d}{d\tau} \log \eta &= \frac{d}{d\tau} \log |\xi^p| - \left( \frac{d}{d\tau} \log s + \partial_\tau \log s |_p \right) \\
	&= \frac{F^p}{\xi^p} - \partial_\tau \log s|_p .
	\end{split}
\label{eq:3.6}
\end{equation}
The temporal derivative yields two nonzero contributions. The first term represents the relative rate of stretching or contraction associated with departures from parallel transport, whereas the second term accounts for the coordinate-transport contribution arising from the temporal variation of the metric.

The temporal evolution of the deviation vector can be derived from the scalar function $g(\cdot,\cdot)$ associated with the metric tensor and the corresponding metric-induced scalar  function constructed from the differential metric (see Appendix D).
\begin{equation}
	\frac{d}{d\tau} {\lVert \bm{\xi} \rVert}^2 = 2g \left( \bm{\xi}, \bm{F} \right) + (\partial_\tau g) (\bm{\xi}, \bm{\xi}) 
\label{eq:3.7}
\end{equation}
We now define the transport deviation ratio of $\eta$ as follows:
\begin{equation}
	\log \frac{\eta_1}{\eta_0} = \int_{\tau_0}^{\tau_1} \frac{F^p}{\xi^p} d\tau - \int_{\tau_0}^{\tau_1} \partial_\tau \log s|_p d\tau 
\label{eq:3.8}
\end{equation}
Alternatively, following the formulation in the original study, the deformability can be expressed directly in terms of the transport deviation ratios $\eta_0$ and $\eta_1$ before and after optimization, respectively, as follows:
\begin{equation}
	\begin{split}
		\eta^{\mathrm{o}} &:= \eta_1 - \eta_0 \\
		&=  \eta_0 \left[ \exp \left( \int_{\tau_0}^{\tau_1} \left\{ \frac{F^p}{\xi^p} - \partial_\tau \log s|_p \right\} d\tau \right) -1\right]
	\end{split}
\label{eq:3.9}
\end{equation}
This quantity provides a measure of the relative contribution of non-parallel transport compared with that of metric variation. Here, $\tau_0$ denotes the reference state, whereas $\tau_1$ denotes a selected state after optimization. Comparison of the approximate estimate of $\eta^{\mathrm{o}}$ with Fig. 4(e) of the original study \cite{anetai2026} suggests that non-parallel transport effects are particularly pronounced at low and intermediate values of $a_w$, where $a_w$ specifies the location of the applied optimization force along the $a$-axis. In contrast, at high values of $a_w$, the non-parallel transport contribution described by Eq. (3.8) is suppressed, and the quantity defined in Eq. (3.9) may become negative.

To express and evaluate the deviation vector in an orthonormal basis, we introduce the following quantities in the fixed coordinate system associated with the initial reference curve, defined by $\Omega_0:=\Omega(a,\tau_0)$ and $s_0:=s(a,\tau_0)$,
\begin{equation}
	\begin{pmatrix} u \\ h \end{pmatrix} = \begin{pmatrix} \xi^p_0/s_0 \\  \xi^q_0  \end{pmatrix}, \;
	\frac{d}{d\tau}\begin{pmatrix} u \\ h \end{pmatrix} = \begin{pmatrix} F^p_0/s_0 \\  F^q_0  \end{pmatrix}
\label{eq:3.10}
\end{equation}
\begin{equation}
	\frac{F^p_0}{s_0} = \frac{F^p}{s} - u \partial_\tau \log s|_p
\label{eq:3.11}
\end{equation}
where $(\xi_0^p,\xi_0^q)$ and $(F_0^p,F_0^q)$ denote the components of the deviation vector and the driving term, respectively, evaluated at the initial state $\tau=\tau_0$. We can then define the geometric power relative to the reference curve $\mathcal{P}_g$ as follows:
\begin{equation}
	\begin{split}
		\mathcal{P}_g &:= \frac{1}{2} \frac{d}{d\tau} {\lVert \bm{\xi} \rVert}^2 = g(\bm{\xi}, \bm{F}) \\
		&= \left( \frac{\xi^p_0 F^p_0}{s_0^2} \right) + \left( \xi^q F^q \right) = u \dot{u} + h \dot{h}
	\end{split}
\label{eq:3.12}
\end{equation}
Explicitly specifying the initial conditions as follows:
\begin{equation}
	\begin{split}
		& \xi^q_0(a, \tau)  := h = \Omega(a,\tau) - \Omega_0(a), \\
		& \xi^q_0(a, \tau_0) = 0, \; F^q_0 = \partial_\tau \Omega.
	\end{split}
\label{eq:3.13}
\end{equation}
Consequently, we obtain the following relation for the norm of the driving vector field $\bm{F}$:
\begin{equation}
	\begin{split}
		{\lVert \bm{F} \rVert} &= \left[ \left( \frac{F^p_0}{s_0} \right)^2 + \left( F^q_0 \right)^2  \right]^{1/2} \\
		&= \left( \dot{u}^2 + \dot{h}^2  \right)^{1/2}
	\end{split}
\label{eq:3.14}
\end{equation}

Meanwhile, with the coordinate system fixed to the reference gEUD curve, the evolution of the curve family is parameterized at a constant rate with respect to the auxiliary parameter $\tau$, as in Eq. (1.19). Substituting $\xi^{p_0}=s_0\eta_0$ into the nonequilibrium transport equation (3.11), we obtain:
\begin{equation}
	F^p = s_0 \frac{d\eta_0}{d\tau} + \eta_0 \frac{d s_0}{d\tau} + \Gamma_0 \frac{d p_0}{d\tau} s_0 \eta_0,
\label{eq:3.15}
\end{equation}
where the connection coefficient $\Gamma_0 = -\kappa_0 \beta_0$. Since the reference metric has no explicit dependence on the auxiliary parameter $\tau$, the chain rule gives:
\begin{equation*}
	\frac{d s_0}{d \tau} = \frac{\partial s_0}{\partial p_0} \frac{d p_0}{d\tau}.
\end{equation*}
Furthermore, using the identity
\begin{equation*}
	\partial_{p_0} s_0 = -\Gamma_0 s_0
\end{equation*}
we obtain the following relation:
\begin{equation}
	\frac{d \eta_0}{d \tau} = \frac{F^{p}}{s_0}
\label{eq:3.16}
\end{equation}
The choice of $\eta$ as the evolution variable eliminates the explicit dependence of the deviation evolution equation on the connection coefficient, allowing the driving force responsible for departures from parallel transport to be directly evaluated.

The deviation between curves in the presence of Riemann curvature $R^{i}_{jkl}$ satisfies the following generalized geodesic deviation equation:
\begin{equation}
	\mathcal{D}_{\tau}^2 \xi^i - R^{i}_{jkl} \dot{x}^j \dot{x}^k \xi^l = \mathcal{A}^i
\label{eq:3.17}
\end{equation}
Here, $\mathcal{A}^i$ denotes the driving term (external-force term) responsible for deviations from geodesic motion. 
\begin{equation}
	\mathcal{A}^i |_{\tau_0}= \mathcal{D}_\tau F^i_0
\label{eq:3.18}
\end{equation}
When considering deviations of the gEUD curve, $R^{i}_{jkl}$ vanishes either because of the intrinsic one-dimensional nature of the curve or, when the auxiliary coordinate system $(p,q)$ is employed, because of the flatness of the underlying metric. Consequently, the curvature-dependent term in the generalized geodesic deviation equation vanishes, and the second covariant derivative of the deviation vector reduces to the external driving term. Expressing the external driving term explicitly in terms of its $p$- and $q$-components, we obtain:
\begin{equation}
	\left(\mathcal{A}^p, \mathcal{A}^q \right)^{\top} =  \left( \dot{F}^p_0 + \Gamma_0 \dot{p} F^p_0, \dot{F}^q_0 \right)^{\top}
\label{eq:3.19}
\end{equation}
Using the general definition of the covariant acceleration ${\alpha}^i$ given below, the external driving term $\mathcal{A}^i$ can be derived as follows:
\begin{equation}
	\begin{split}
		& \alpha^i = \ddot{x}^i + \Gamma^i_{jk} \dot{x}^j \dot{x}^k, \\
		& \mathcal{A}^i = \xi^j \partial_j \alpha^i + \Gamma^i_{jk} \xi^j \alpha^k.
	\end{split}
\label{eq:3.20}
\end{equation}
Therefore, when the deviation vector $\bm{\xi}$ is a variation field associated with a family of curves satisfying the commutation condition $[ {\bm{V}}, \bm{\xi}]=0 $, the driving term $\bm{\mathcal{A}}$ can be identified with the covariant variation of the acceleration field $\bm{\alpha}$ along $\bm{\xi}$, namely, .
\begin{equation}
	\bm{\mathcal{A}} = \nabla_{\bm{\xi}}\bm{\alpha}.
\label{eq:3.21}
\end{equation}
Even in a flat ambient space, the deviation between curves can evolve in the presence of a spatially nonuniform acceleration field. Therefore, nonzero Riemannian curvature of the ambient space is not a necessary condition for the evolution of deviations between curves.

\renewcommand{\theequation}{4.\arabic{equation}}
\setcounter{equation}{0}
\subsection{\label{sec:level2} Curvature operator and bending deformation of gEUD curves}
Similarly, let $\beta_0$, $s_0$, and $\kappa_0$ denote the slope, arc-length scaling factor, and curvature of the reference gEUD curve, respectively. Introducing a perturbation from the reference curve as $\Omega=\Omega_0+\varepsilon h$, the first variation of the curvature can be expressed as follows:
\begin{equation}
	\delta \kappa = {\frac{d}{d \epsilon}}\kappa \left( \Omega \right)|_{\epsilon = 0} = \frac{1}{s_0^3} \left[ \partial_a^2 - 3\kappa_0 \beta_0 s_0 \partial_a \right]h
\label{eq:4.1}
\end{equation}
 where $h$ represents the vertical displacement of $\Omega$ from the reference curve, and $\varepsilon$ is a perturbation parameter introduced to evaluate the variation. The curvature operator $\mathcal{K}_0$ can be expressed in terms of the connection coefficients as follows:
\begin{equation}
	\mathcal{K}_0 h := \delta \kappa = \frac{1}{s_0} \left( \partial_{p_0}^{2} + 2\Gamma^{p_0}_{p_0 p_0} \partial_{p_0}  \right) h
\label{eq:4.2}
\end{equation}
The curvature operator $\mathcal{K}$ characterizes the first-order response of the curvature to a perturbation $h$ about the reference curve $\Omega_0$, such that
\begin{equation}
	\kappa[\Omega_0 + h] - \kappa[\Omega_0] = \mathcal{K}_0 h + \mathcal{O}(h^2)
\label{eq:4.3}
\end{equation}
The curvature operator $\mathcal{K}_0$ is the Fréchet derivative (linearization operator) of the curvature functional $\kappa[\Omega]$ evaluated at the reference curve $\Omega_0$. 
By imposing appropriate boundary conditions and properly accounting for the zero modes, an inverse of the curvature operator $\mathcal{K}_0$ can be defined on a suitably restricted function space (see Appendix E). In the $(p,q)$ coordinate system, these operators are defined along the reference curve coordinates $(p_0,q_0)$ as follows:
\begin{equation}
	\begin{split}
	& \mathcal{K}_0 :=  \frac{1}{s_0} \left( \partial_{p_0}^{2} + 2\Gamma_0 \partial_{p_0}  \right), \\
	& \mathcal{K}^*_0 :=  \frac{1}{s_0} \left( \partial_{p_0}^{2} -(\partial_{p_0} \Gamma_0 + {\Gamma_0}^2) \right),
	\end{split}
\label{eq:4.4}
\end{equation}
where $\Gamma_0 = \Gamma^{p_0}_{p_0p_0} = -\kappa_0 \beta_0$. 
To characterize the bending deformation of the gEUD curve, we introduce the following relationship between the effective bending rigidity (B) and the geometric factor $\eta_b$:
\begin{equation}
B(p_0) = B_0 \eta_{\mathrm{b}}(p_0).
\label{eq:4.5}
\end{equation}
Here, $B_0$ represents the baseline bending rigidity arising from external constraints imposed by the surrounding conditions on the dose region associated with the gEUD curve under consideration. The bending moment $M_{\mathrm{elastic}}$ associated with a curvature variation $\delta\kappa$ is then given by: $M_{\mathrm{elastic}} = B \delta\kappa$. Therefore, in the Euler–Bernoulli beam, the bending energy functional $\mathcal{E}_b$ can be defined in terms of the distributed load $w$ and the corresponding vertical displacement $h$ as follows:
\begin{equation}
\mathcal{E}_{\mathrm{b}} [h] = \frac{1}{2} \int_{\Omega} B(p_0) (\mathcal{K}_0 h)^2 dp_0 - \int_{\Omega} w(p_0) h(p_0) dp_0
\label{eq:4.6}
\end{equation}
Using Eq. (4.4), the following relation holds:
\begin{equation}
		 \mathcal{K}^*_0 B \mathcal{K}_0 h = w \;
		 \implies h =  \left( \mathcal{K}^*_0 B \mathcal{K}_0 \right)^{-1} w
\label{eq:4.7}
\end{equation}
Equation (4.7) can be interpreted as a Green's function–type response. The resulting operator equation establishes a direct mathematical connection between the differential geometry of the reference gEUD curve and its bending response to an applied load. In particular, the connection coefficient associated with geometric transport enters the curvature operator and its formal adjoint, thereby determining the geometric correction to the bending response. For example, under loading in the high-$a$ region, where $\kappa \to 0$ and $\beta \to 0$, the connection coefficients $\Gamma$ vanish asymptotically, and Eq. (4.7) becomes:
\begin{equation}
w(p_0) = \partial_{p_0}^2 \left[ B (p_0) \partial_{p_0}^2 h \right] 
\label{eq:4.8}
\end{equation}
This is the well-known fourth-order differential equation governing the deflection of a beam under a distributed load.

Furthermore, when the rate of the gEUD curve's response to optimization is taken into account, the model can be extended to incorporate Kelvin–Voigt-type viscoelastic behavior. Similarly, introducing the viscosity coefficient $\zeta$ and the corresponding geometric correction factor $\eta_{\mathrm{v}}$, the relationship between $\zeta$ and the baseline viscosity coefficient $\zeta_0$ can be expressed as follows:
\begin{equation}
\zeta(p_0) = \zeta_0 \eta_{\mathrm{v}}(p_0).
\label{eq:4.9}
\end{equation}
The bending moment incorporating viscous dissipation and the corresponding Rayleigh dissipation potential can be defined as follows:
\begin{equation}
	M_{\mathrm{viscous}} = \zeta_0 \eta_{\mathrm{v}}(p_0) \partial_\tau (\delta \kappa) 
	= \zeta_0 \eta_{\mathrm{v}}(p_0) \mathcal{K}_0(\partial_\tau h)
\label{eq:4.10}
\end{equation}
\begin{equation}
	\mathcal{R} [\dot{h}] = \frac{1}{2} \int_{\Omega} \zeta(p_0) (\mathcal{K}_0 \dot{h})^2 dp_0
\label{eq:4.11}
\end{equation}
where $\dot{h} = \partial_\tau h= \partial h / \partial \tau$ represents the rate of deformation with respect to the evolution parameter $\tau$. Within the framework of a dissipative evolution model, the distributed load can be expressed as follows:
\begin{equation}
	w = \mathcal{K}^{*}_0 \zeta \mathcal{K}_0 (\dot{h}) + \mathcal{K}^{*}_0 B \mathcal{K}_0 h.
\label{eq:4.12}
\end{equation}
where the first term defines:
\begin{equation}
	\frac{\delta \mathcal{R}}{\delta \dot{h}} := \mathcal{K}^{*}_0 \zeta \mathcal{K}_0 (\dot{h}) .
\label{eq:4.13}
\end{equation}
The quasi-static equilibrium condition is then expressed by the following variational relation:
\begin{equation}
	\frac{\delta \mathcal{R}}{\delta \dot{h}} + \frac{\delta \mathcal{E}_\mathrm{b}}{\delta h} = 0
\label{eq:4.14}
\end{equation}
Furthermore, multiplying both sides by $\dot{h}$ and integrating yields the following instantaneous power balance relation:
\begin{equation}
	\begin{split}
	\int_{\Omega} w \dot{h} \, dp_0 &= \int_{\Omega} \zeta \left( \mathcal{K}_0 \dot{h} \right)^2  dp_0  \\
	&+ \frac{d}{d \tau} \left[   \frac{1}{2} \int_{\Omega} B(p_0) (\mathcal{K}_0 h)^2 \, dp_0 \right].
	\end{split}
\label{eq:4.15}
\end{equation}


\renewcommand{\theequation}{5.\arabic{equation}}
\setcounter{equation}{0}
\subsection{\label{sec:level2} Bending moment and effective moment arm}
The gEUD curve $\Omega(a)$ is inherently subject to strong geometric constraints: it exhibits a monotonically increasing, sigmoidal profile, asymptotically approaching the minimum and maximum doses as $a \to -\infty$ and $a \to +\infty$, respectively (see Appendix A). Here, we introduce a structural reaction, $\mathrm{w_R}$, that resists deformation of the gEUD curve and opposes the optimization weight $w$, thereby preserving its geometric profile.
\begin{equation}
	(\mathcal{K}^{*}_0 B \mathcal{K}_0) h = w - \mathrm{w_R}
\label{eq:5.1}
\end{equation}
For the bending moment $M := B \mathcal{K}_0 h$, introducing an arbitrary admissible variation $\varphi$ and invoking the principle of energy balance yields:
\begin{equation}
	\delta E = \int_{\Omega} M \mathcal{K}_0 \varphi \, dp_0 - \int_\Omega (w- \mathrm{w_R}) \varphi  \, dp_0
\label{eq:5.2}
\end{equation}
The first term on the right-hand side can be rewritten as follows:
\begin{equation}
	\begin{split}
		\int_{\Omega} M \mathcal{K}_0 \varphi  &\, dp_0 \\
		&=  \int_\Omega \frac{M}{s_0} \left( \partial_{p_0}^2 + 2 \Gamma_0 \partial_{p_0} \right)  \varphi  \, dp_0 \\
		&= \int_{\Omega} \left[ \partial_{p_0}^2 \left( \frac{M}{s_0} \right) -2 \partial_{p_0} \left( \frac{\Gamma_0 M}{s_0} \right)  \right] \varphi \, dp_0\\
		&+ \left[ \frac{M}{s_0} (\partial_{p_0} \varphi) - \left\{ \partial_{p_0} \left( \frac{M}{s_0} \right) - \frac{2\Gamma_0 M}{s_0} \right\} \varphi \right]_{p_{-}}^{p_{+}}
	\end{split}
\label{eq:5.3}
\end{equation}
The last term represents a boundary form. Restricting our consideration to cases in which this term vanishes, we obtain the following adjoint formulation:
\begin{equation}
	\begin{split}
		\mathcal{K}^{*}_0 M &= \left[ \partial_{p_0}^2 \left( \frac{M}{s_0} \right) -2\partial_{p_0} \left( \frac{\Gamma_0 M}{s_0} \right)  \right] \\
		 &= \frac{1}{s_0} \left[ \partial_{p_0}^2  - \left( \partial_{p_0}\Gamma_0 + {\Gamma_0}^2 \right)  \right] M,
	\end{split}
\label{eq:5.4}
\end{equation}
where the adjoint curvature operator $\mathcal{K}^{*}_0$ is identical to that defined in Eq. (4.4). Therefore, from the stationarity condition:
\begin{equation}
	\begin{split}
	\delta E &= 0 \\ 
	&\implies  \left[ \partial_{p_0}^2  - \left( \partial_{p_0}\Gamma_0 + {\Gamma_0}^2 \right) \right] M   = s_0 \left( w- \mathrm{w_R}\right) .
	\end{split}
\label{eq:5.5}
\end{equation}

Using the expression for the covariant jerk in Eq. (1.19), we obtain:
\begin{equation}
	\partial_{p_0}^2 M - \frac{J^{p_0}}{\Lambda^3} M = s_0(w-\mathrm{w_R})
\label{eq:5.6}
\end{equation}
This equation reveals that the curvature-variation-based bending model of the reference curve and the covariant jerk along the auxiliary trajectory are governed by a common geometric coefficient. Here, $\Lambda = dp_0/d\tau$ is assumed to be constant, and $J^{p_0}$ denotes the $p_0$-component of the covariant jerk. Covariant acceleration measures the local departure from geodesic motion, whereas covariant jerk describes the covariant rate of change of this departure, capturing both its magnitude and direction. Here, the following relation holds:
\begin{equation*}
	\begin{split}
		(\partial_p + \Gamma) & (\partial_p - \Gamma) M \\
		&= (\partial_p + \Gamma)(\partial_p M - \Gamma M) \\
		&= \partial_p^2 M - (\partial_p \Gamma) M - \Gamma (\partial_p M) + \Gamma (\partial_p M) - \Gamma^2 M \\
		&= \partial_p^2 M - (\partial_p \Gamma + \Gamma^2)M.
	\end{split}
\end{equation*}
Using $\partial_{p_0} = (1/s_0) \partial_a $, Eq. (5.6) can be rewritten in terms of the $a$-coordinate as follows:
\begin{equation}
	\frac{d}{da} \left[ \frac{1}{s_0^3} \frac{d}{da} (s_0 M) \right] = s_0 \left( w - \mathrm{w_R} \right)
\label{eq:5.7}
\end{equation}
Consequently, we obtain a second-order ordinary differential equation governing the bending moment. This differential equation admits the following general solution for $M$:
\begin{equation}
	\begin{split}
		M(a) = \frac{C_{M0} + C_{M1} \chi(a, a_*)}{s_0(a)} 
			+  \int_{a_*}^{a} G(a,l) \mathrm{W}(l) dl. 
	\end{split}
\label{eq:5.8}
\end{equation}
Here, $C_{M0}$ and $C_{M1}$ are integration constants determined by the boundary or initial conditions, the net load $\mathrm{W} = w-\mathrm{w_R}$, and the nonlocal effective geometric moment arm, $\chi(a)$, defined as follows:
\begin{equation}
	\begin{split}
		\chi(a, a_*) =  \int_{a_*}^{a} s_0(r)^3 dr.
	\end{split}
\label{eq:5.9}
\end{equation}
The third term is rewritten by interchanging the order of integration and introducing the following Volterra-type Green's kernel:
\begin{equation}
		G(a, l) =  \frac{s_0(l)}{s_0(a)} \chi(a, l)
\label{eq:5.10}
\end{equation}
This function reflects how the nonlocal transmission $\chi(a,l)$ is geometrically modulated by $s_0(l)$ at the loading point $a_w=l$ and by $s_0(a)$ at an arbitrary observation point $a$. For the case in which the loading point precedes the observation point along the $a$-axis $(a_w<a)$, the expression takes the following form when the direction of integration and the boundary conditions are explicitly specified:
\begin{equation}
	\begin{split}
		\chi(l,a) &= -\chi(a,l) \\
		&\implies  G(l, a) =  -\frac{s_0^2(a)}{s_0^2(l)} G(a, l)
	\end{split}
\label{eq:5.11}
\end{equation}
Introducing the generalized shear force $\mathcal{V}(a)$, 
\begin{equation}
	\mathcal{V}(a) := \frac{1}{s_0^3(a)} \frac{d}{da} \left( s_0 (a) M(a) \right),
\label{eq:5.12}
\end{equation}
and we can rewrite Eq. (5.7) as follows:
\begin{equation}
	 \frac{d}{da} \left( s_0 M \right) = s_0^3 \mathcal{V}, \;
	 \frac{d \mathcal{V}}{da} = s_0 \mathrm{W}.
\label{eq:5.13}
\end{equation}
This formulation recovers the fundamental structure of beam theory, in which the distribution of the generalized bending moment $(s_0M)$ is governed by the generalized shear force $\mathcal{V}$. Therefore,
\begin{equation}
	\frac{d^2 }{d \chi^2} \left( s_0 M \right) = \frac{\mathrm{W}}{s_0^2}.
\label{eq:5.14}
\end{equation}

Furthermore, expanding Eq. (5.7) yields
\begin{equation}
	\begin{split}
		(\partial_a^2 M) &- \frac{\beta_0 (\partial_a \beta_0)}{1+{\beta_0}^2} (\partial_a M) \\
			&+ \left[ \frac{(\partial_a \beta_0)^2 + \beta_0 (\partial_a^2 \beta_0)}{1+{\beta_0}^2} - \frac{4{\beta_0}^2 (\partial_a \beta_0)^2}{(1+{\beta_0}^2)^2} \right] M \\
			&= (1+{\beta_0}^2)^{3/2} (w - \mathrm{w_R}).
	\end{split}
\label{eq:5.15}
\end{equation}
The first term represents the distribution of the bending moment, while the second term accounts for the adjustment of the moment gradient arising from the geometric correction $s_0 \Gamma_0$. The third term represents a geometric potential associated with $-s_0^2(\partial_{p_0}\Gamma_0+{\Gamma_0}^2)$, which can be interpreted in terms of covariant jerk in the auxiliary coordinate system and may contribute to the suppression or amplification of the response to the driving force, depending on its sign.

\renewcommand{\theequation}{6.\arabic{equation}}
\setcounter{equation}{0}
\subsection{\label{sec:level2} Dose leverage effect}
The effective geometric moment arm $\chi(a, a_w)$ quantifies the cumulative geometric contribution of the intervening segment of the reference gEUD curve to moment transmission from the loading point $a_w$ to the observation point $a$. The moment arm density is given by the following expression:
\begin{equation}
	{\partial_a} \chi = {s_0}^3
\label{eq:6.1}
\end{equation}
Here, we consider the following relation:
\begin{equation*}
	\frac{\partial}{\partial p_0} \log \left( \partial_a \chi \right) = 3\kappa_0 \beta_0 = -3\Gamma_0
\end{equation*}
Therefore,
\begin{equation}
	\begin{split}
		{\partial_a} \chi(a, a_w) &= {s_0}^3(a_w) \exp \left( 3 \int_{p_0(a_w)}^{p_0(a)} \kappa_0 \beta_0 dp \right) \\
		&=  \left( s_0 (a_w) \frac{\xi^p (p_0(a))}{\xi^p (p_0(a_w))} \right)^3,
	\end{split}
\label{eq:6.2}
\end{equation}
Thus, the deviation $\xi^p$ associated with parallel transport from the reference curve (Eq. (1. 11)) appears explicitly in the resulting expression.

Expressing the bending-induced displacement explicitly in the $a$-coordinate according to Eq. (4.7) yields the following relation:
\begin{equation}
	\begin{split}
		\mathcal{K}_0 h &= \partial_a \left( s_0^{-3}  \partial_a h\right) \\
			&\implies \partial_a \left( s_0^{-3}  \partial_a h\right) = \frac{M}{B}.
	\end{split}
\label{eq:6.3}
\end{equation}
Successive integration of this equation with respect to $a$ yields the following expression for the displacement $h(a)$:
\begin{equation}
	\begin{split}
		h(a) &= \left[ C_{h0} + C_{h1} \chi(a, a_{*}) \right] + \int_{a_{*}}^{a} \chi(a,r) \frac{M(r)}{B(r)} dr \\
		&= h_{\mathrm{hom}} + h_{\mathrm{load}}, 
	\end{split}
\label{eq:6.4}
\end{equation}
where $C_{h0}$ and $C_{h1}$ are integration constants associated with the null modes of the linearized curvature operator, corresponding to uniform vertical translation and geometric tilting, respectively. Here, $h_{\mathrm{hom}}$ denotes the contribution from the homogeneous solution and $h_{\mathrm{load}}$ represents the load-induced particular solution associated with bending deformation. Substituting the expression for the bending moment yields:
\begin{equation}
	h_{\mathrm{load}}(a) = \int_{a_{*}}^{a} \frac{\chi(a,r)}{B(r)} \left( \int_{a_{*}}^{r} G(r,l) W(l) dl \right) dr
\label{eq:6.5}
\end{equation}
Interchanging the order of integration allows us to define the following composite Green's kernel $\mathcal{G}$:
\begin{equation}
	\begin{split}
		\mathcal{G}(a,l) &= \int_{l}^{a} \frac{\chi(a,r) G(r,l)}{B(r)} dr \\
			&=  s_0(l) \int_{l}^{a} \frac{\chi(a,r) \chi(r,l)}{s_0(r) B(r)} dr
	\end{split}
\label{eq:6.6}
\end{equation}
Therefore, 
\begin{equation}
	h_{\mathrm{load}}(a) = \int_{a_*}^{a} \mathcal{G} (a, l) W(l) dl
\label{eq:6.7}
\end{equation}
Thus, the applied optimization load generates a bending moment that is transmitted along the curve. The resulting curvature variation is governed by the local resistance to bending and ultimately gives rise to the displacement of the curve.
\begin{equation*}
	\begin{split}
		\underbrace{W}_{\mathrm{net \, load}} &\longrightarrow \underbrace{M}_{\mathrm{bending \, moment}} \\
									& \longrightarrow \underbrace{\delta \kappa}_{\mathrm{curvature \, variation}} \\
									& \longrightarrow \underbrace{h}_{\mathrm{curve \, displacement}} 
	\end{split}
\end{equation*}
In contrast, the component that cannot be accommodated by bending deformation manifests itself as a dose leverage effect through the tilting mode of the homogeneous solution $h_{\mathrm{hom}}$. In particular, for the mode associated with $C_{h1}$, the ratio of the resulting displacements is equal to the ratio of the corresponding effective moment arms, $chi(a, a_w)$.
\begin{equation}
	\frac{h_\mathrm{tilt}(a)}{h_\mathrm{tilt}(a_w)} = \frac{\chi(a,a_{*})}{\chi(a_w,a_{*})}, (a_w \neq a_*)
\label{eq:6.8}
\end{equation}
Here, $a$, $a_w$, and $a_*$ denote the observation point, the loading point, and the origin of the effective moment arm, respectively, on the gEUD curve. Equation (6.8) characterizes the relative displacement of the pure geometric tilting mode. The amplitude of this mode is determined by the boundary conditions and the balance between the applied optimization load and structural reactions. Therefore, although the sign reversal of the tilting displacement follows directly from the geometry of the effective moment arm, its contribution to the actual optimization response depends on the excitation of this mode. The choice of $a_*=a_\kappa$ provides a geometrically motivated reference point rather than implying a physical fulcrum.
For a vanishing bending moment, Eq. (6.3) yields the displacement $h_{\mathrm{tilt}}$ that preserves curvature to first order:
\begin{equation}
	\partial_a h_{\mathrm{tilt}} = C_{h1} s_0^3.
\label{eq:6.9}
\end{equation}
Using $\theta_0=\arctan\beta_0$, the first variation of the tangent angle for a displacement that preserves curvature to first order is given by
\begin{equation}
	\delta \theta_0 = \frac{\partial_a h_{\mathrm{tilt}}}{s_0^2} = C_{h1}s_0
\label{eq:6.10}
\end{equation}
The integration constant $C_{h1}$ can thus be interpreted as a geometrically normalized infinitesimal tilt angle, with first-order curvature invariance arising from the exact cancellation between the contributions of tangent-angle variation and local arc-length variation. 
\begin{equation*}
	\begin{split}
		\delta \kappa_0 &= \delta \left( \partial_{p_0} \theta_0 \right) =  \delta \left( \frac{1}{s_0} \partial_a \theta_0 \right) \\
		&= \frac{\delta s_0}{s_0} \partial_a \theta_0 +  \frac{1}{s_0} \partial_a \delta \theta \\
		&= -  \left( C_{h1} \beta_0 s_0 \right) \kappa_0  + \frac{1}{s_0} \left( C_{h1} \kappa_0 \beta_0 s_0^2 \right) = 0
	\end{split}
\end{equation*}
Moreover, since $s_0$ is strictly positive along the gEUD curve, the sign of $\chi$ is governed entirely by the ordering of the integration limits.
\begin{equation}
	\chi(a,a_*) 
	\begin{cases}
		\le 0 & (a \le a_*) \\
		= 0 & (a = a_*) \\
		\ge 0 & (a \ge a_*) \\
	\end{cases}
\label{eq:6.11}
\end{equation}
Taking the stationary point of curvature $a=a_\kappa$ as the reference point $a_*$ of the effective moment arm, we consider Eqs. (6.8) and (6.11) together. For a load applied in the low-$a$ region, the geometric correction increases the magnitude of $\chi$, whereas the resulting upward deflection at an observation point $a_H$ in the high-$a$ region, although possible, remains relatively small. Conversely, for a load applied in the high-$a$ region, the response at an observation point $a_L$ in the low-$a$ region is geometrically amplified, resulting in a pronounced upward deflection. When these rotational responses dominate over the translational (tugging) and bending responses of the curve, the counteracting displacement becomes prominent as a dose leverage effect.

For a load applied in the intermediate-$a$ region, however, the effective moment arm is geometrically compressed. As indicated by Eq. (5.11), the mechanism governing the spatial redistribution of the bending moment becomes more pronounced, favoring bending and translational responses over the rotational response and thereby attenuating the dose leverage effect.

\section{\label{sec:level1} Results and Discussion \protect}
In this section, we present the numerical evaluation of the geometric quantities characterizing the gEUD curve shown in Fig. 4. For the clinical case examined in the original study, optimization weights were applied at $a_w=1$, $6.5$, and $15$ with a target reduction of 5 Gy in the corresponding gEUD values relative to the reference gEUD curve. Figure 4 presents the resulting dose distributions, histograms, and gEUD curves.
\begin{figure}
	\centering
	\includegraphics[width=0.95\columnwidth]{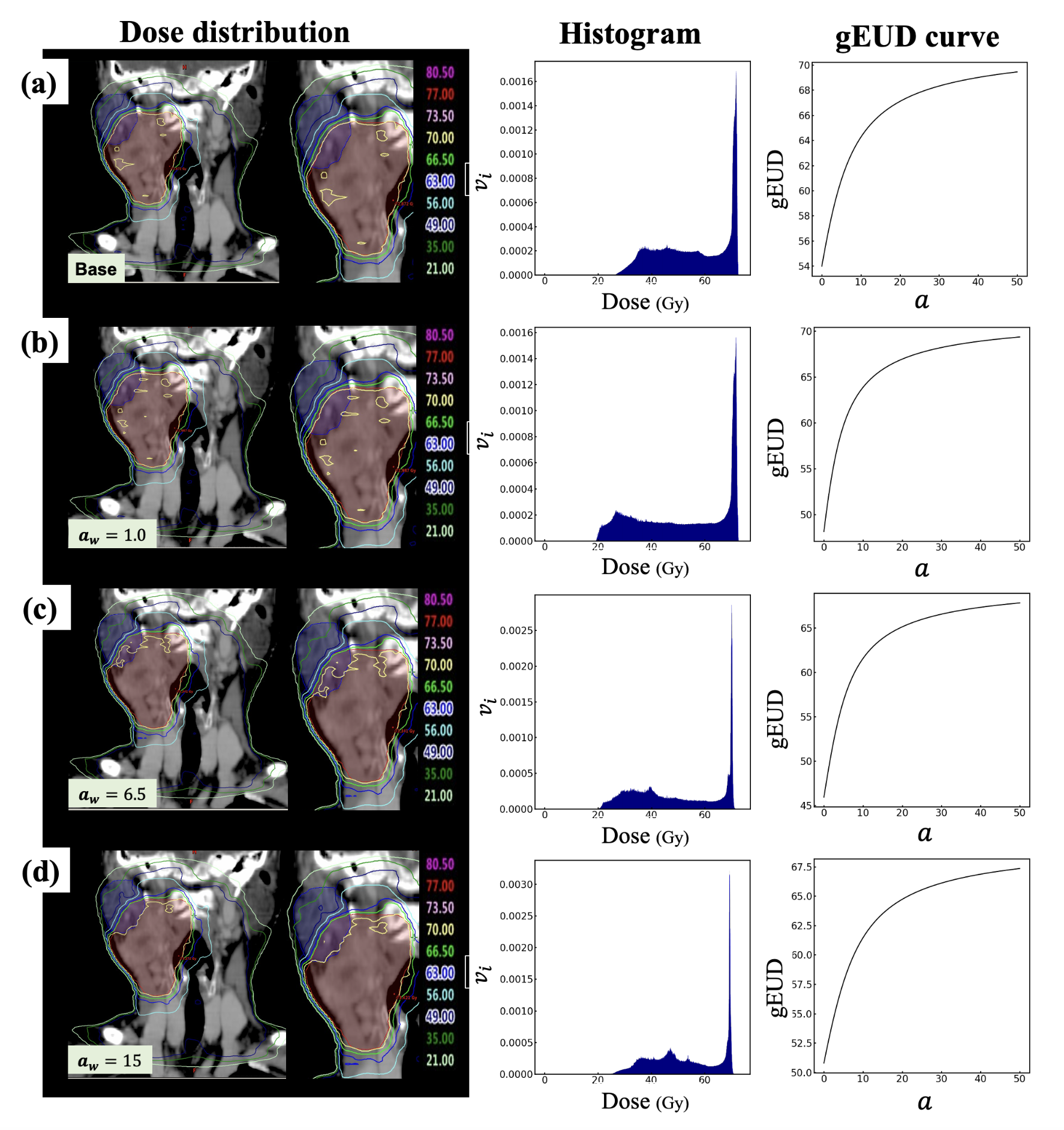}
	\caption{Dose distributions, differential dose–volume histograms (dDVHs), and gEUD curves for (a) the reference state and (b)–(d) the optimized states obtained by applying optimization weights at $a_w=1$, $6.5$, and $15$, respectively, with a target reduction of 5 Gy in the corresponding gEUD values.}
	\label{fig:wide}
\end{figure}

\subsection{\label{sec:level2} Geometric response of the gEUD curve to optimization}
Figure 5 shows the geometric quantities characterizing the reference and optimized gEUD curves obtained by applying optimization weights at $a_w=1.0$, $6.5$, and $15$. The resulting changes in the gEUD curves exhibited distinct geometric characteristics depending on the location of the applied optimization weight (Fig. 5(a)).

The connection coefficient $\Gamma$ exhibited a pronounced peak in the low-to-intermediate $a$ region, followed by a rapid decrease toward zero with increasing $a$ (Fig. 5(b)). The peak magnitude of $\Gamma$ increased markedly for $a_w=1.0$ and $6.5$ relative to the reference curve, whereas it decreased for $a_w=15$. 

Correspondingly, the covariant jerk $J^p$, evaluated under the condition $\Lambda=1$, exhibited both positive and negative extrema, with greater variations observed for optimization at lower values of $a_w$ (Fig. 5(c)). 
Equation (5.6) can be recast in terms of a Schrödinger-type operator with an effective geometric potential $U_g$:
\begin{equation*}
		[-\partial_p^2 + U_g (p)] M = -sW,
\end{equation*}
where, 
\begin{equation*}
	\begin{split}
		 U_g(p) & := \partial_p \Gamma + \Gamma^2 = \frac{J^p}{\Lambda^3} \\
		 &= -\kappa^2-\beta \partial_p \kappa.
	\end{split}
\end{equation*}
The geometric potential governing the spatial distribution of the bending moment is strongly dependent on the location of the applied optimization weight. Within the present Schrödinger-type formulation, the geometric potential governs the spatial redistribution of the bending moment. The low-$a$ region is characterized by a positive geometric potential, whereas the intermediate-$a$ region involves a transition between positive and negative potentials, reflecting the competing contributions of $\partial_p\Gamma$ and $\Gamma^2$. In the high-$a$ region, the geometric potential asymptotically vanishes, and the governing equation approaches the conventional bending-moment equation of the Euler–Bernoulli beam. These findings provide a potential-based interpretation of the three optimization regimes previously classified in terms of the slope and curvature of the gEUD curve.

The effective geometric moment arm $\chi$ exhibited a pronounced increase in the low-$a$ region, particularly for $a_w=1.0$ and $6.5$ (Fig. 5(d)). In contrast, the profile obtained for $a_w=15$ remained nearly identical to that of the reference curve. Although the moment arm increased approximately linearly in the high-$a$ region for all optimization conditions, the differences accumulated in the low-$a$ region were maintained. This behavior reflects the nonlocal cumulative contribution of the curve geometry to moment transmission, even in regions where the local slope and curvature become negligible. However, the geometric tilting mode is considered over a finite interval of the $a$-axis relevant to optimization, because its unrestricted extension to infinity would generally be incompatible with the boundedness of the gEUD curve.

The parallel-transported deviation component $\xi^p$ exhibited a more pronounced decrease for optimization at $a_w=1.0$ and $6.5$, whereas the profile obtained for $a_w=15$ remained relatively close to that of the reference curve (Fig. 5(e)). The geometric deviation ratio $\eta$ also exhibited distinct profiles in the low-to-intermediate $a$ region, while converging toward unity in the high-$a$ region irrespective of the optimization condition (Fig. 5(f)).

Taken together, these findings demonstrate that optimization at low-to-intermediate values of $a_w$ is accompanied by substantial changes in both the local geometric coefficients and the nonlocal effective moment arm. In contrast, optimization at a high value of $a_w$ produces relatively modest changes in these geometric quantities despite an observable reduction in gEUD. These distinct geometric responses are consistent with the weighting-point-dependent deformation characteristics underlying the dose leverage effect described in the original study. A particularly noteworthy finding is that the geometric effects accumulated in the low-$a$ region persist in the high-$a$ region through the effective geometric moment arm, even when the local connection coefficient and covariant jerk become negligible. This distinction between local geometric resistance and nonlocal moment transmission provides a mathematical basis for interpreting the spatially distributed response of the gEUD curve to a localized optimization load. Furthermore, the connection coefficient, covariant jerk, effective geometric moment arm, and parallel-transported deviation are not independent geometric descriptors but are interconnected through the arc-length factor $s$. The present results therefore provide a unified geometric interpretation of the weighting-point-dependent optimization response, extending the mechanical analogy introduced in the original study.
\begin{figure}
	\centering
	\includegraphics[width=0.95\columnwidth]{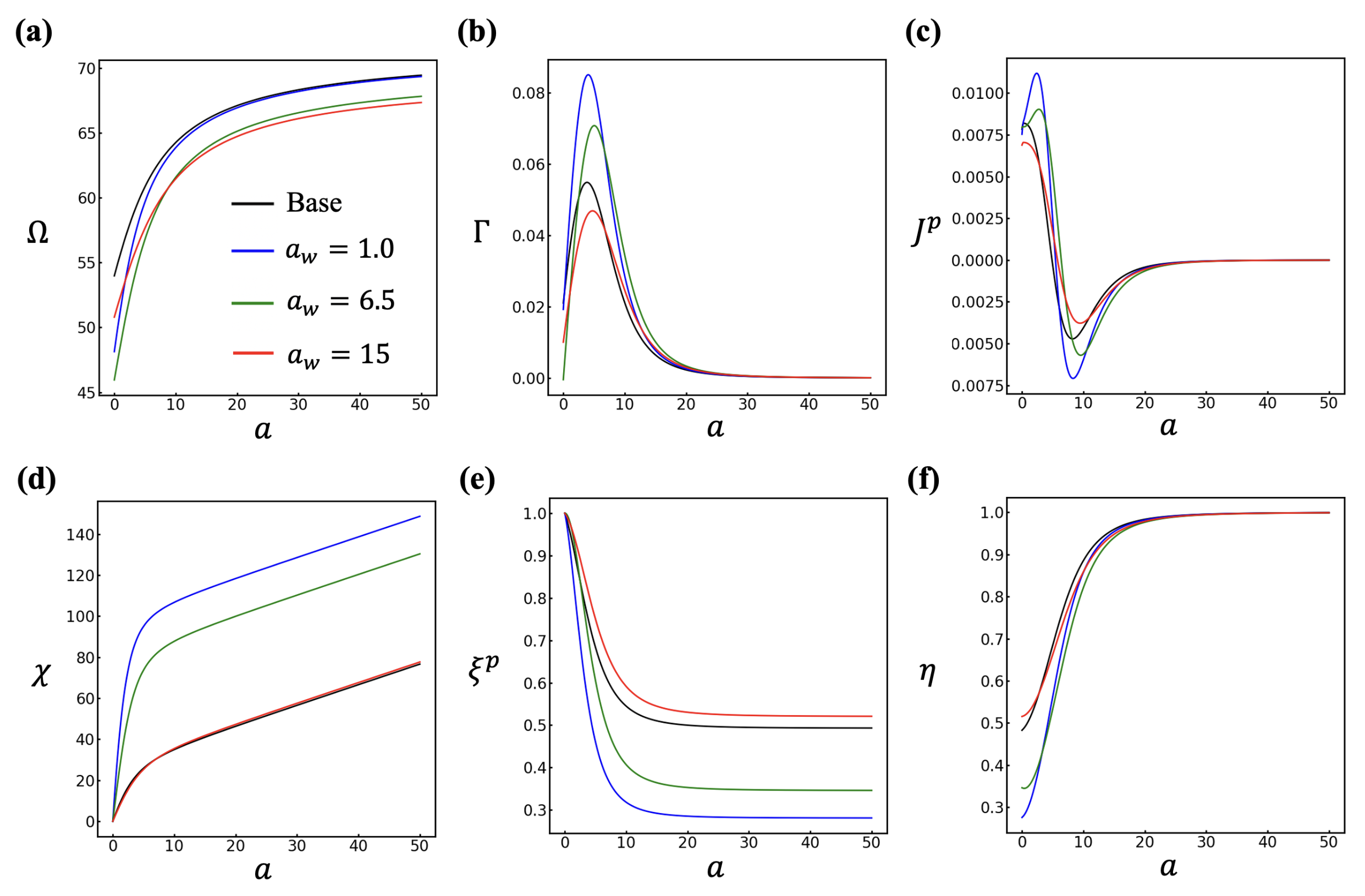}
	\caption{Changes in the gEUD curve and its associated geometric quantities. Black: reference state; blue, green, and red: optimized states with optimization weights applied at $a_w=1.0$, $6.5$, and $15$, respectively. (a) gEUD curve $\Omega$, (b) the connection coefficient $\Gamma$, (c) the geometric term associated with the covariant jerk $J^p$, evaluated under the condition $\Lambda = 1$, (d) effective geometric moment arm $\chi$, (e) deviation associated with parallel transport $\xi^p$, and (f) normalized deviation $\eta$. }
	\label{fig:wide}
\end{figure}

\subsection{\label{sec:level2} Optimization response in relation to the geometry of the reference gEUD curve}
To further investigate the relationship between the geometry of the reference gEUD curve and the actual optimization response, Fig. 6 presents the gEUD deviation, $\Delta\mathrm{gEUD}=\Omega_1-\Omega_0$, as a function of the geometric quantities evaluated for the reference curve.

As shown in Fig. 6(a), the spatial distribution of $\Delta\mathrm{gEUD}$ along the $a$-axis differed substantially depending on the location of the applied optimization weight. Optimization at $a_w=1.0$ resulted in a pronounced dose reduction predominantly in the low-$a$ region, whereas optimization at $a_w=6.5$ produced a substantial dose reduction extending over a broader range of $a$. In contrast, optimization at $a_w=15$ resulted in a relatively uniform displacement of the gEUD curve.

The relationships between $\Delta\mathrm{gEUD}$ and the connection coefficient $\Gamma_0$ and covariant jerk $J^{p_0}$ exhibited non-monotonic, multi-branch profiles (Figs. 6(b) and 6(c)). These profiles arise from the non-monotonic spatial distributions of the corresponding geometric quantities along the reference curve. Consequently, the actual optimization response cannot be uniquely characterized by either of these local geometric coefficients alone. This observation is consistent with the theoretical formulation in which these quantities constitute the curvature operator and its adjoint rather than directly determining the curve displacement.

A particularly noteworthy relationship was observed between $\Delta\mathrm{gEUD}$ and the effective geometric moment arm $\chi_0$ (Fig. 6(d)). For optimization at $a_w=1.0$ and $6.5$, the response exhibited approximately linear segments followed by nonlinear transitions toward a plateau. In contrast, the response obtained for $a_w=15$ exhibited relatively small variations over the entire range of $\chi_0$. Within the present theoretical framework, the linear component of the displacement with respect to $\chi_0$ corresponds to a curvature-preserving deformation mode, whereas departures from linearity reflect bending-induced curvature variations. Indeed, from Eq. (6.3), we obtain
\begin{equation*}
	\begin{split}
		& \frac{dh}{d\chi_0} = \frac{1}{s_0^3} \frac{dh}{da}, \\
		&  \frac{d^2h}{d\chi_0^2} = \frac{1}{s_0^3} \frac{d}{da} \left( \frac{1}{s_0^3} \frac{dh}{da} \right) = \frac{1}{s_0^3} \mathcal{K}_0 h.
	\end{split}
\end{equation*}
Therefore,
\begin{equation*}
		M = B \delta \kappa = Bs_0^3 \frac{d^2 (\Delta gEUD)}{d\chi_0^2}.
\end{equation*}

The relationships of $\Delta\mathrm{gEUD}$ with the parallel-transported deviation component $\xi^{p_0}$ and the geometric deviation ratio $\eta_0$ exhibited predominantly monotonic trends for optimization at $a_w=1.0$ and $6.5$ (Figs. 6(e) and 6(f)). In contrast, the response obtained for $a_w=15$ showed a substantially weaker dependence on these quantities. These findings are consistent with the weighting-point-dependent geometric resistance to deformation discussed in the original study.

Collectively, these results illustrate the distinction between the local geometric coefficients governing the differential response of the gEUD curve and the cumulative geometric quantities characterizing its spatially distributed displacement. In particular, the effective geometric moment arm provides a geometrically adapted coordinate for distinguishing curvature-preserving displacement from bending-induced deformation.

An important consequence of the present formulation is that the effective geometric moment arm provides a natural coordinate for separating the deformation modes of the gEUD curve. Because the curvature operator can be expressed as $\mathcal K_0h=s_0^3(d^2h/d\chi^2)$, a displacement that is linear in $\chi$ belongs to the null space of the linearized curvature operator. Conversely, deviations from this linear relationship correspond directly to curvature variations and, through the effective bending rigidity, to bending moments. Thus, the relationship between the actual optimization-induced displacement and $\chi$ provides a direct means of distinguishing curvature-preserving and bending-induced responses. This operator-based interpretation is particularly significant because it connects the observed dose leverage behavior to the mathematical structure of the curve deformation, without requiring the leverage mechanism itself to be postulated as a mechanical analogy.

\begin{figure}
	\centering
	\includegraphics[width=0.95\columnwidth]{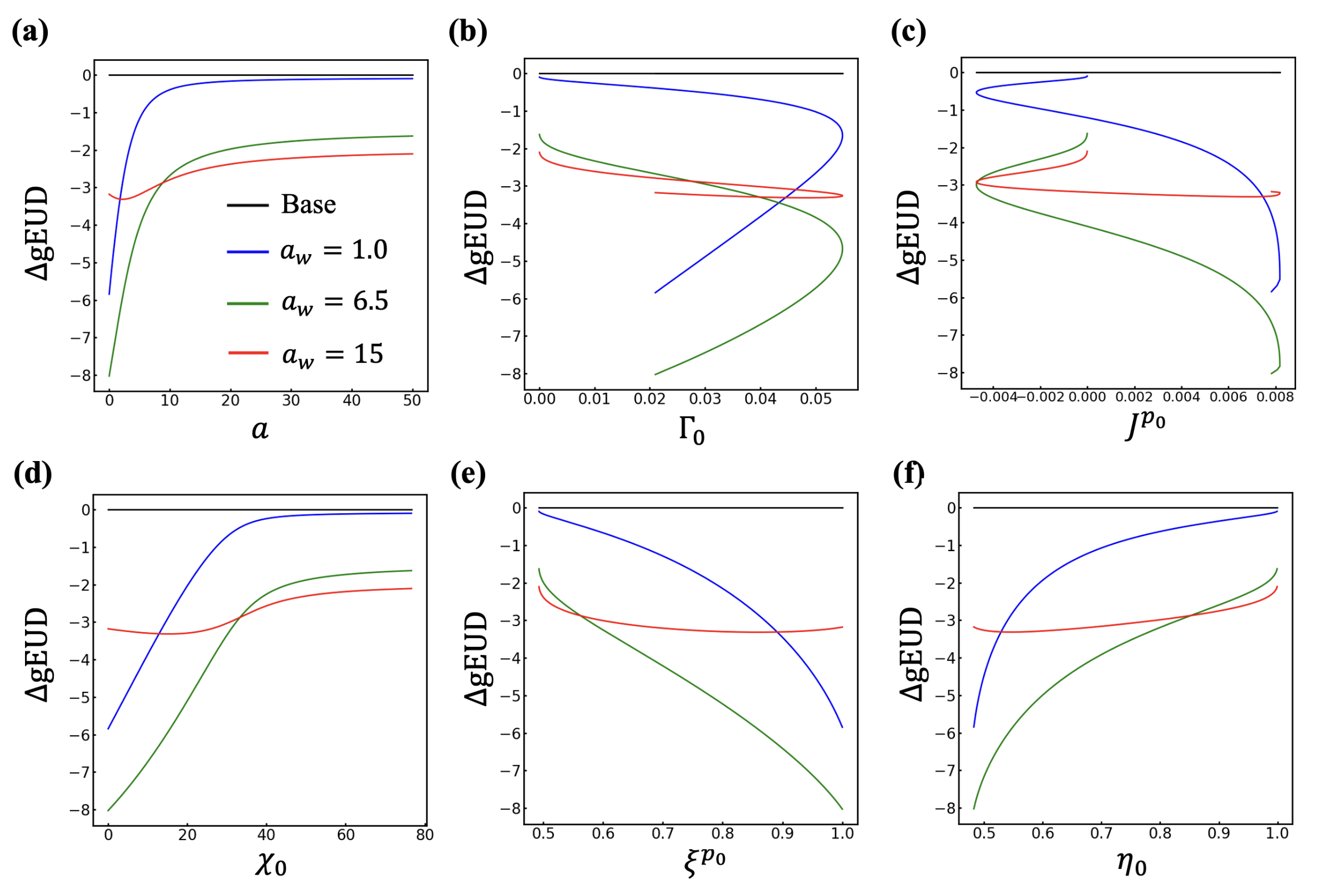}
	\caption{gEUD deviation $\Delta\mathrm{gEUD}$ interpreted in terms of the geometric quantities of the reference curve. Black: reference state; blue, green, and red: optimized states with optimization weights applied at $a_w=1.0$, $6.5$, and $15$, respectively. (a)  $a$, (b) the connection coefficient $\Gamma_0$, (c) the geometric term associated with the covariant jerk $J^{p_0}$, evaluated under the condition $\Lambda = 1$, (d) effective geometric moment arm $\chi_0$, (e) deviation associated with parallel transport $\xi^{p_0}$, and (f) normalized deviation $\eta_0$. }
	\label{fig:wide}
\end{figure}

\subsection{\label{sec:level2} Differential mechanical response and the emergence of the dose leverage effect}
To further elucidate the mechanical origin of the dose leverage effect, Fig. 7 presents the first-, second-, and third-order derivatives of the actual gEUD displacement with respect to the effective geometric moment arm $\chi_0$, together with the corresponding linearized curvature variation, $M/B$.

The first derivative exhibited pronounced positive values in the low-$a$ region for optimization at $a_w=1.0$ and $6.5$, with the latter exhibiting a broader spatial distribution (Fig. 7(a)). In contrast, optimization at $a_w=15$ resulted in a substantially smaller response, accompanied by a negative displacement gradient in the low-$a$ region. This behavior indicates the emergence of a counteracting displacement tendency on the opposite side of the loading point.

The second derivative, which characterizes departures from the curvature-preserving displacement modes, exhibited pronounced negative peaks for optimization at $a_w=1.0$ and $6.5$ (Fig. 7(b)). The corresponding third derivative also exhibited substantial variations in the intermediate-$a$ region, reflecting the spatial redistribution of the geometrically normalized bending response (Fig. 7(c)). These variations occurred approximately within the region characterized by the negative geometric potential shown in Fig. 5(c), suggesting that this region plays an important role in the transition between bending-dominated and weakly bending responses.

The linearized curvature variation $M/B$ was most pronounced for optimization at $a_w=1.0$, followed by that at $a_w=6.5$, whereas its magnitude was substantially smaller for $a_w=15$ (Fig. 7(d)). Notably, the relative magnitudes of the responses at $a_w=1.0$ and $6.5$ differed between Figs. 7(b) and 7(d). This difference reflects the geometric amplification associated with the arc-length factor $s_0^3$, through which the geometrically normalized bending response is converted into the curvature variation.

Collectively, these results suggest that optimization in the low- and intermediate-$a_w$ regions induces substantial bending deformation, whereas optimization in the high-$a_w$ region is accompanied by relatively small curvature variations despite finite gEUD displacements. The latter behavior is consistent with a greater relative contribution of curvature-preserving displacement modes, including uniform translation and geometric tilting.

As described by Eq. (6.8), the displacement associated with the geometric tilting mode is proportional to the effective geometric moment arm. When the loading and observation points lie on opposite sides of the geometric pivot, their tilt-induced displacements have opposite signs. Consequently, optimization in the high-$a_w$ region may induce a counteracting displacement in the low-$a$ region, partially offsetting the intended dose reduction.

The dose leverage effect is therefore not merely a consequence of the local resistance to bending but can be interpreted as a manifestation of the nonlocal redistribution of the optimization response between bending deformation and curvature-preserving displacement modes, governed by the geometry of the gEUD curve. The present results provide a differential geometric interpretation of the weighting-point-dependent mechanical behavior described qualitatively in the original study.

\begin{figure}
	\centering
	\includegraphics[width=0.95\columnwidth]{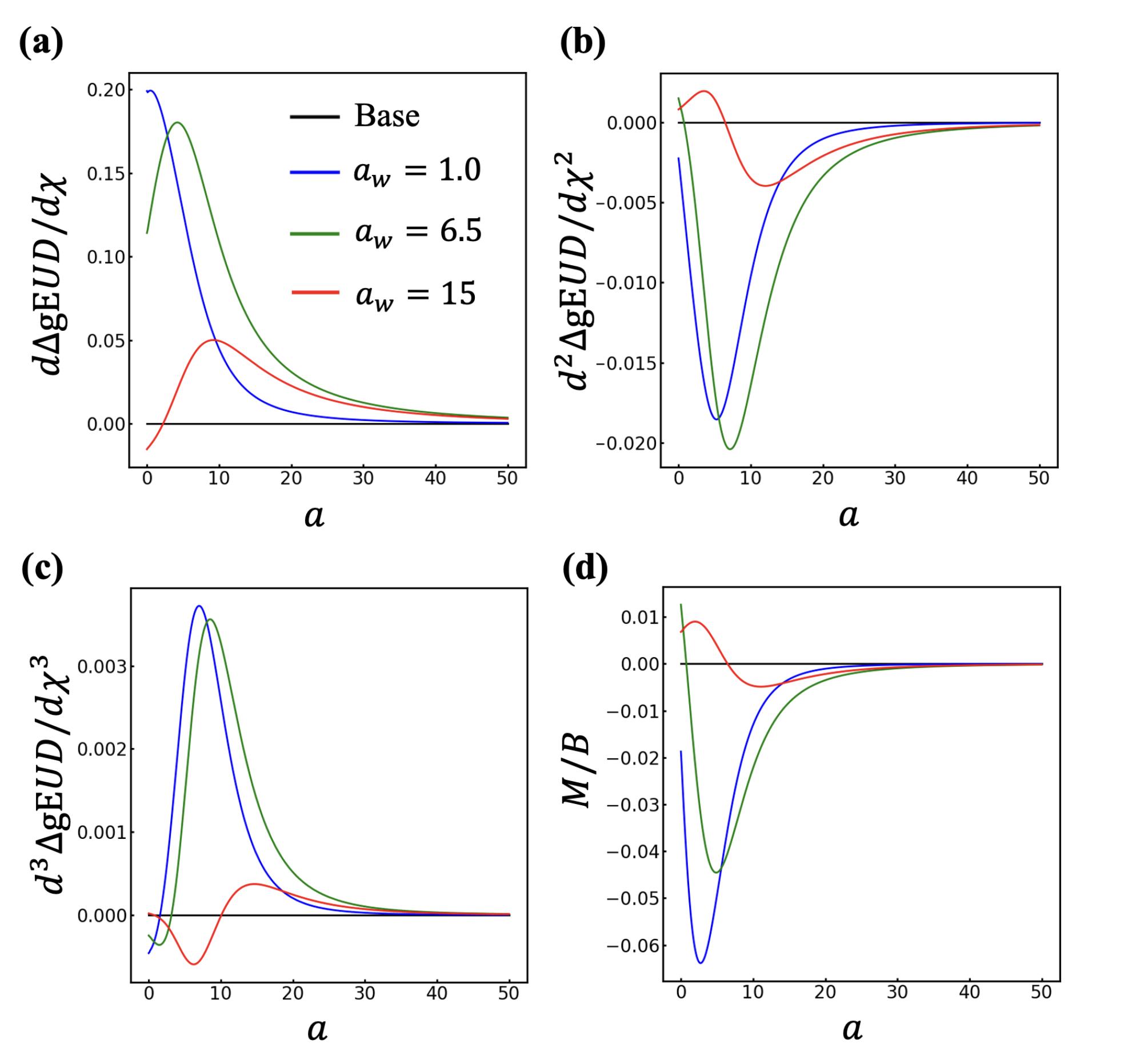}
	\caption{Differential mechanical responses of the gEUD curve to optimization, evaluated using the effective geometric moment arm $\chi_0$ of the reference curve. 
	(a) First derivative, (b) second derivative, and (c) third derivative of the actual gEUD displacement $\Delta\mathrm{gEUD}$ with respect to $\chi_0$, 
	and (d) the corresponding linearized curvature variation, $M/B$. 
	The black, blue, green, and red lines represent the reference state and the optimized states 
	obtained with optimization weighting points $a_w=1.0$, $6.5$, and $15$, respectively.}
	\label{fig:wide}
\end{figure}

\section{\label{sec:level1} Conclusion \protect}
In this study, we established a differential-geometric and variational framework for the transport and deformation of the gEUD curve, extending the mechanical interpretation proposed in our previous work. By deriving the curvature operator and its formal adjoint, we demonstrated that the geometric connection coefficient enters explicitly into the governing equation for bending deformation. Furthermore, the geometric potential associated with this operator was shown to coincide with the connection-dependent term in the covariant jerk under constant auxiliary-coordinate transport.

A central result of this study is the derivation of the effective geometric moment arm, $\chi$, from the governing differential equation. The resulting displacement can be decomposed into curvature-preserving modes and bending-induced deformation. In particular, the geometric tilting mode arises naturally from the null space of the linearized curvature operator, and its spatial displacement is proportional to $\chi$. This establishes a mathematical mechanism by which displacement at one location on the gEUD curve can be accompanied by an oppositely directed displacement at another location, depending on the boundary conditions and the relative contributions of the deformation modes.

Numerical evaluation using actual radiotherapy optimization results revealed distinct deformation characteristics depending on the location of the optimization weighting point. The relationship between the actual gEUD displacement and the effective moment arm further distinguished approximately curvature-preserving responses from bending-dominated responses, supporting the theoretical interpretation.

These findings demonstrate that the geometric mechanism underlying the dose leverage effect emerges as a mathematical consequence of the curvature operator and its associated deformation modes, rather than being introduced solely through a mechanical analogy. The present framework therefore provides a theoretical basis for understanding the nonlocal response of the gEUD curve to optimization constraints and offers a systematic foundation for interpreting and designing gEUD-based optimization strategies.

\section*{Ethical approval}
The study protocol was reviewed and approved by the Institutional Review Board and Independent Ethics Committee of Kansai Medical University (approval no. 2022065). Informed consent was obtained through an opt-out procedure, and individuals who declined participation were excluded from the study. All procedures were performed in accordance with the relevant guidelines and regulations, the principles of the Declaration of Helsinki, and applicable local statutory requirements.

\section*{No conflict of interest}
The author declares that there are no conflicts of interest to disclose.

\section*{AI use statement}
During the preparation of this work, the authors used ChatGPT (GPT-6, OpenAI) to improve the readability and language of the manuscript, as well as to verify calculations and identify potential mathematical errors. After using this tool, the authors independently verified all calculations, reviewed and edited the content as needed, and take full responsibility for the content of the publication.

\section*{Data availability statement}
Derived data and calculation code supporting the findings of this study are available from the corresponding author Y. A. on request.

\section*{Acknowledgments}
This work was partly supported by [grant numbers 18K15650, 25K19118] from the Japan Society for the Promotion of Science.


\appendix
\renewcommand{\theequation}{A.\arabic{equation}}
\setcounter{equation}{0}
\renewcommand{\thefigure}{A\arabic{figure}}
\setcounter{figure}{0}
\section*{Appendix}
\subsection*{\label{sec:level2} Appendix A: Fundamental Characteristics of the gEUD Curve}
\begin{figure*}[t]
	\centering
	\includegraphics[width=0.95\textwidth]{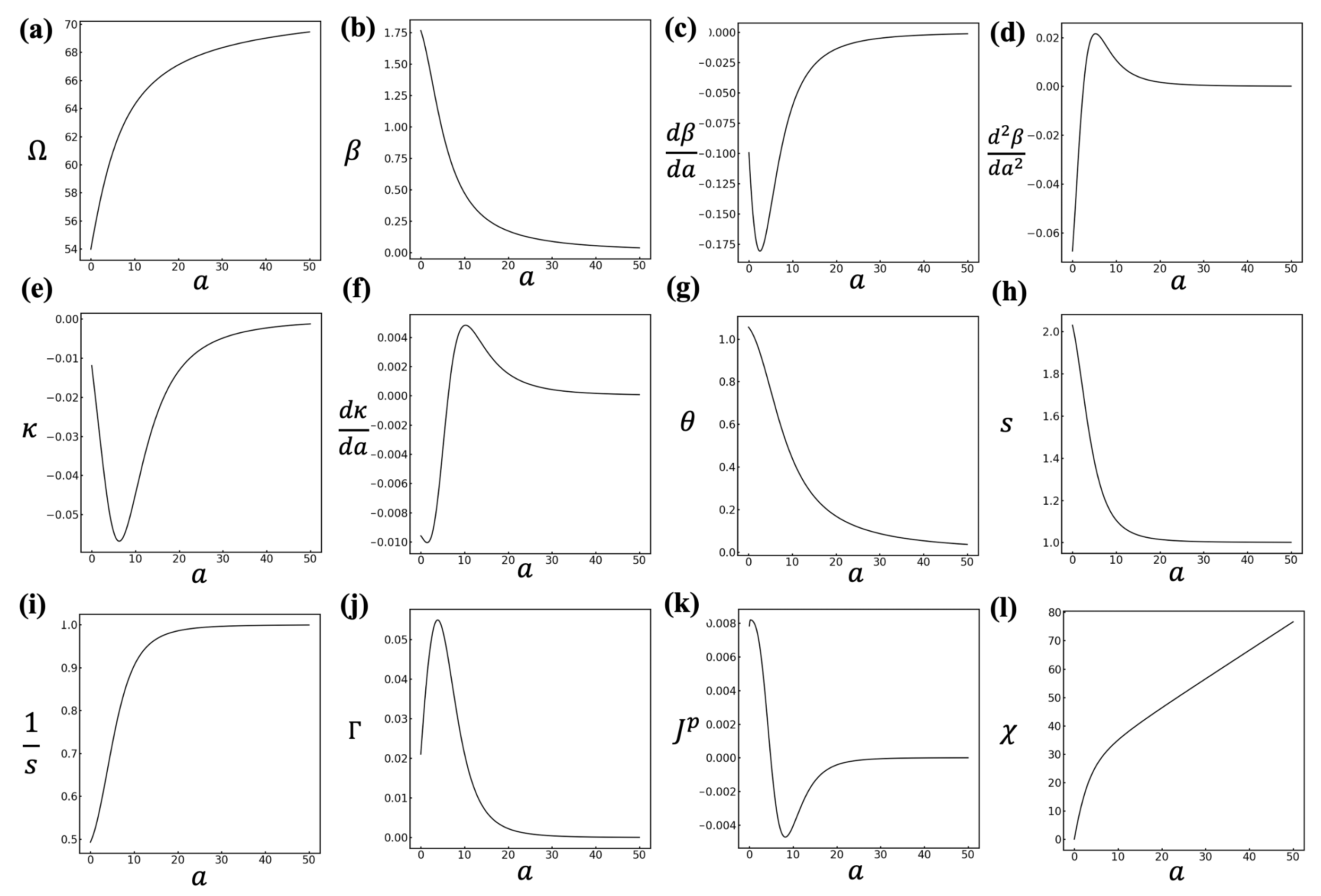}
	\caption{Geometric quantities associated with the gEUD curve. 
	(a) gEUD curve $\Omega$, 
	(b) slope $\beta$, 
	(c) first derivative of the slope $d\beta/da$, 
	(d) second derivative of the slope $d^2\beta/da^2$, 
	(e) curvature $\kappa$, (f) curvature derivative $d\kappa/da$, 
	(g) tangent angle $\theta=\arctan\beta$, 
	(h) arc-length factor $s$, (i) reciprocal of the arc-length factor $s^{-1}$,
	(j) connection coefficient $\Gamma$ in the auxiliary $p$-coordinate, 
	(k) $p$-component of the covariant jerk $J^p$, and
	(l) effective geometric moment arm $\chi$.}
	\label{fig:wide}
\end{figure*}

The gEUD curve, defined as $\Omega \equiv \Omega(a) \geq 0$, is expressed in terms of the following generalized mean:
\begin{equation}
\Omega (a):= \left( \sum_{i} v_i {x_i}^a \right) ^{1/a}
\label{eq:A1},
\end{equation}
Here, we define $v := v(x) \geq 0$ as the net volume receiving a dose $x \geq 0$, which is discretized into dose–volume histogram bins as $X := {x_i \mapsto v_i}$, with $\sum_i v_i = 1$. Introducing the logarithmically transformed dose variable $Y := {y_i}$, where $y_i := \log x_i$, the generating kernel of the gEUD can be expressed as follows:
\begin{equation}
K(a) := \sum_{i} v_i {x_i}^a
\label{eq:A2}.
\end{equation}
Then, we can  obtain
\begin{equation}
\mathrm{log}K = \mathrm{log} \left( \sum_i v_i e^{ay_i}  \right) = a \mathrm{log} \Omega 
\label{eq:A3}.
\end{equation}
By treating $Y=\log X$ as a discrete random variable with probability mass function $P(Y=y_i)=v_i$, Eq. (A.3) can be identified with the cumulant-generating function of $Y$. Accordingly, expanding $\log K$ in a Taylor series about $a=0$ yields the following expression in the vicinity of the origin:
\begin{equation}
\log K(a) = \sigma_1 a + \frac{\sigma_2}{2!}a^2 +  \frac{\sigma_3}{3!}a^3 +\cdots 
\label{eq:A4}.
\end{equation}
Here, $\sigma_n$ denotes the $n$-th cumulant of the logarithmically transformed dose variable $Y=\log X$. Therefore,
\begin{equation}
\Omega(a)|_{a=0} = \exp (\sigma_1) = \exp (\mathbb{E} (\log X))
\label{eq:A5}.
\end{equation}
\begin{equation}
\frac{d}{da} \log \Omega(a) |_{a=0} = \frac{\sigma_2}{2} = \frac{1}{2}\mathrm{Var}(\log X)
\label{eq:A6}.
\end{equation}
\begin{equation}
\frac{d^2}{da^2} \log \Omega(a) |_{a=0} = \frac{\sigma_3}{3} = \frac{1}{3}{\sigma_3}(\log X)
\label{eq:A7}.
\end{equation}
Thus, the curve height $\Omega$, slope $\beta$, and curvature $\kappa$ are related to statistical properties of the underlying within-group distribution, including its mean and variance. To further characterize these relationships, we introduce an (a)-dependent probability distribution $\rho_i(a)$, defined as follows:
\begin{equation}
\rho_i(a):= \frac{v_i e^{ay_i}}{\sum_j v_j e^{ay_i}} =  \frac{v_i {x_i}^a}{\sum_j v_j {x_j}^a}
\label{eq:A8},
\end{equation}
\begin{equation}
\frac{d{\rho_i}}{da}=\rho_i \left( y_i - \frac{d}{da} \log K \right) 
\label{eq:A9}.
\end{equation}
Therefore,
\begin{equation}
\frac{d}{da} \log K(a) = \sum_i {\rho}_i y_i = \mathbb{E}_{\rho} [Y]
\label{eq:A10},
\end{equation}
\begin{equation}
\frac{d^2}{da^2} \log K(a) = \mathbb{E}_{\rho} [Y^2] - \left( \mathbb{E}_{\rho} [Y] \right)^2 = \mathrm{Var}_{\rho}[Y] \geq 0
\label{eq:A11}.
\end{equation}
Accordingly, $\rho_i(a)$ constitutes a one-parameter exponential family, with $\log K(a)$ serving as its log-partition function. The corresponding Fisher information is given by
\begin{equation}
	\begin{split}
		I(a) &:= \mathbb{E} \left[  \left( \frac{\partial}{\partial a} \log \rho_i(a) \right)^2 \right] 
		\\ &= \mathrm{Var}_{\rho}[Y] = \frac{d^2}{da^2} \log K(a).
	\end{split}
\label{eq:A12}
\end{equation}
Consequently, the one-dimensional statistical manifold $\mathcal{M}={\rho(a)\in I}$, parameterized by $a$, is endowed with the Fisher–Rao metric, given by:
\begin{equation}
ds^2 = I(a) da^2
\label{eq:A13},
\end{equation}
Here, the Fisher information $I(a)$ is distinct from the metric coefficient associated with the arc-length parameterization of the gEUD curve.
Now, we obtain the following relationship:
\begin{equation}
	\begin{split}
		\frac{d}{da} \log \Omega &= \frac{d}{da} \left( \frac{1}{a}\log K \right) 
		\\ &=  \frac{1}{a^2} \left(  a \frac{d}{da} \log K - \log K\right).
	\end{split}
\label{eq:A14}
\end{equation}
Moreover, from Eq. (A9)
\begin{equation}
\log \frac{\rho_i}{v_i} = ay_i - \log K
\label{eq:A15}.
\end{equation}
The Kullback–Leibler (KL) divergence of the probability distribution $\rho(a)$ from the reference distribution $v(a)$ is given by
\begin{equation}
	\begin{split}
	D_{\mathrm{KL}}(\rho || v) &:= \sum_i \rho_i \log \frac{\rho_i}{v_i} = a\mathbb{E}_{\rho}[Y] - \log K
	\\ &= a \frac{d}{da} \log K - \log K.
	\end{split}
\label{eq:A16}
\end{equation}
Therefore, the gradient $beta \geq 0$, and the gEUD curve is monotonically increasing with respect to $a$.
\begin{equation}
\beta := \frac{d\Omega}{da} = \Omega \frac{d}{da} \log \Omega = \frac{\Omega}{a^2}D_{\mathrm{KL}}(\rho || v) \geq 0.
\label{eq:A17}
\end{equation}
Here, the second derivative of $\Omega$ is given by the following expression $(a \neq 0)$, from which its sign cannot be uniquely determined in general:
\begin{equation}
	\begin{split}
	\frac{d^2 \Omega}{da^2} &= \Omega \left[ \frac{d^2}{da^2}  \log \Omega  + \left( \frac{d}{da} \log \Omega \right)^2  \right]
	\\ &=  \Omega \left[ \left( \frac{\mathrm{Var}_{\rho}[Y]}{a} - \frac{2D_{\mathrm{KL}}(\rho || v)(a)}{a^3} + \frac{D_{\mathrm{KL}}(\rho || v)(a)^2}{a^4} \right) \right]
	\end{split}
\label{eq:A18}
\end{equation}
As established by Eq. (A4), $\Omega(a)$ remains continuous at $a=0$, and
 \begin{equation*}
 	\begin{split}
	\Omega(0) &= \exp(\sigma_1) = \exp \left( \sum_i v_i \log x_i \right), \\
	\frac{d\Omega}{da} |_{a=0} &= \Omega(0)\left( \frac{\sigma_2}{2} \right), \\
	\frac{d^2 \Omega}{da^2} |_{a=0} &= \Omega(0)\left( \frac{{\sigma}^2_2}{4} + \frac{\sigma_3}{3} \right).
 	\end{split}
\end{equation*}
To examine the condition for a unique inflection point, we introduce the following parameters, $\mathfrak{M}$ and $\mathfrak{R}$:
\begin{equation}
\mathfrak{M}(a):= \frac{1}{\Omega} \left( \frac{d\Omega}{da} \right) = \frac{\beta}{\Omega} > 0,
\label{eq:A19}
\end{equation}
\begin{equation}
\mathfrak{R}(a):= -\frac{1}{\mathfrak{M}^2} \left( \frac{d\mathfrak{M}}{da} \right)
\label{eq:A20}.
\end{equation}
Equation (A18) can be rewritten as follows:
\begin{equation}
\frac{d^2 {\Omega}}{da^2} = \Omega {\mathfrak{M}}^2 (1-\mathfrak{R})
\label{eq:A21}.
\end{equation}
Then, 
\begin{equation}
\frac{d \mathfrak{R}}{da} = \frac{1}{\mathfrak{M}^3}  \left[ 2\left( \frac{d \mathfrak{M}}{da}\right)^2 - {\mathfrak{M}} \left( \frac{d^2 {\mathfrak{M}}}{da^2}\right) \right]
\label{eq:A22}.
\end{equation}
If the following condition holds for all $a$, strict monotonicity is guaranteed for $\mathfrak{R}$.
\begin{equation}
2\left( \frac{d \mathfrak{M}}{da}\right)^2 > {\mathfrak{M}} \left( \frac{d^2 {\mathfrak{M}}}{da^2}\right)
\label{eq:A23}.
\end{equation}
Furthermore, by the continuity of $\mathfrak{R}$, for $a_0$ and $a_1$ satisfying $a_0 < 1 < a_1$,
\begin{equation}
\mathfrak{R}(a_0) < \mathfrak{R}(a_{\mathrm{if}}) = 1 < \mathfrak{R}(a_1),  \exists ! \in (a_0, a_1)
\label{eq:A24}.
\end{equation}
If there exists a value $a=a_{\mathrm{if}}$ satisfying the above condition becomes,
\begin{equation}
	\left\{
	\begin{aligned}
	\frac{d \Omega^2}{da^2} >0 \, (a<a_\mathrm{if}), \\
	\frac{d \Omega^2}{da^2} =0  \, (a=a_\mathrm{if}), \\
	\frac{d \Omega^2}{da^2} <0  \, (a>a_\mathrm{if}).
	\end{aligned}
	\right.
\label{eq:A25}
\end{equation}
Equation (A25) provides a mathematical condition for the existence of a unique inflection point, thereby rigorously characterizing the sigmoidal behavior of the gEUD curve assumed in the original study. 

Figure A1 illustrates the fundamental geometric quantities associated with the gEUD curve considered in this study for $a>0$. The corresponding function $\mathfrak{M}$ and the evaluation of the single-inflection-point condition are shown in Fig. A2.  Since the monotonically increasing gEUD curve is bounded below by $D_{\min}$ and above by $D_{\max}$, it possesses at least one inflection point, provided that the dose distribution is non-degenerate. For the example considered in this study, the condition $\mathfrak{R}=1$ is found to be satisfied in the negative-$a$ region, indicating the existence of an inflection point at $a<0$.

\begin{figure}
	\centering
	\includegraphics[width=0.95\columnwidth]{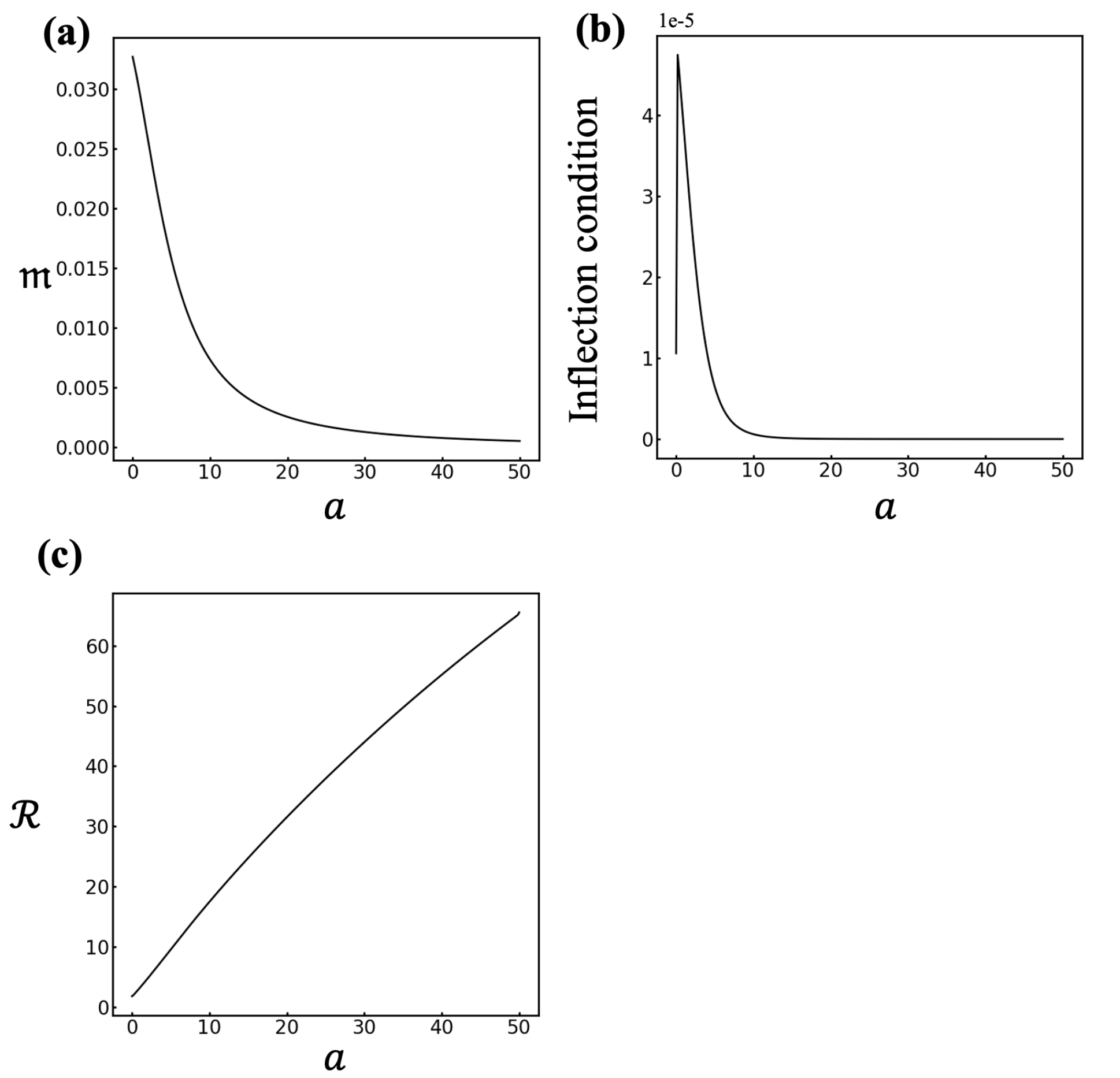}
	\caption{(a) The function $\mathfrak{M}:= \beta/\Omega$. (b) The single-inflection-point condition expressed in terms of $\mathfrak{M} (Eq. (A23))$.
	(c) The function $\mathfrak{R}$, illustrating its monotonic increase.}
	\label{fig:wide}
\end{figure}

\renewcommand{\theequation}{B.\arabic{equation}}
\setcounter{equation}{0}
\subsection*{\label{sec:level2} Appendix B: Covariant jerk}
Let $(\mathcal{M},g)$ be a Riemannian manifold equipped with local coordinates $(x^1,x^2,\ldots,x^n)$, where the metric tensor is expressed as $g=g_{ij},dx^i\otimes dx^j$. The Levi–Civita connection is the unique affine connection satisfying both metric compatibility, $\nabla_k g_{ij}=0$, and the torsion-free condition, $\Gamma^i_{jk}=\Gamma^i_{kj}$. Therefeore,
\begin{equation}
{\partial}_j g_{kl} + {\partial}_k g_{jl} - {\partial}_l g_{jk} =  2\Gamma^{m}_{jk} g_{ml}
\label{eq:B1}.
\end{equation}
Contracting both sides of this equation with the inverse metric tensor $g^{ij}$, we obtain the connection coefficients as follows:
\begin{equation}
	g_{ml} = \frac{1}{2} g^{il} \left( {\partial}_j g_{kl} + {\partial}_k g_{jl} - {\partial}_l g_{jk} \right)
\label{eq:B2}.
\end{equation}
Now, we introduce the following notation for differentiation with respect to the parameter $\tau$:
\begin{equation}
\dot{x}^i := {\partial}_{\tau} x^i = \frac{\partial x^i}{\partial \tau}
\label{eq:B3}.
\end{equation}
Let $\gamma(\tau)=x^i(\tau)$ be a smooth curve with tangent vector $\bm{V}=\dot{x}^i\partial_i$. For a vector field $\bm{Y}=Y^i\partial_i$ along $\gamma$, the covariant derivative of (Y) along the curve is defined as follows:
\begin{equation}
\mathcal{D}_{\tau} Y^i = \dot{Y}^i + \Gamma^{i}_{jk} \dot{x}^j Y^k
\label{eq:B4}.
\end{equation}
Applying this definition to the velocity vector field $V^i$, the covariant acceleration $A^i$ is obtained as follows:
\begin{equation}
A^i = {\mathcal{D}}_{\tau} V^i= \ddot{x}^i + \Gamma^{i}_{jk} \dot{x}^j \dot{x}^k
\label{eq:B5}.
\end{equation}
Furthermore, the derivative of the acceleration with respect to the parameter $\tau$ yields
\begin{equation}
\frac{d A^i}{d \tau} = \dddot{x}^i + \left( {\partial}_l \Gamma^{i}_{jk} \right) \dot{x}^l \dot{x}^j \dot{x}^k + \Gamma^{i}_{jk} \ddot{x}^j \dot{x}^k + \Gamma^{i}_{jk} \dot{x}^j \ddot{x}^k 
\label{eq:B6}.
\end{equation}
By applying the chain rule,
\begin{equation}
\frac{d \Gamma^{i}_{jk}}{d \tau} = \left( {\partial}_l \Gamma^{i}_{jk} \right) \dot{x}^l
\label{eq:B7},
\end{equation}

\begin{equation}
\Gamma^{i}_{jk} \dot{x}^j A^k = \Gamma^{i}_{jk} \dot{x}^j \ddot{x}^k + \Gamma^{i}_{jk} \Gamma^{k}_{mn}  \dot{x}^j \dot{x}^m \dot{x}^n
\label{eq:B8}.
\end{equation}
Therefore, we obtain covariant jerk $\bm{J}$ as follows \cite{kalbouneh2025}:
\begin{equation}
	\begin{split}
		J^i &= {\mathcal{D}}_{\tau} A^i = \frac{dA^i}{d \tau} + \Gamma^{i}_{jk} \dot{x}^j A^k  \\
		&= \dddot{x}^i + 3\Gamma^{i}_{jk} \dot{x}^j \ddot{x}^k +\left( {\partial}_l \Gamma^{i}_{jk} \right) \dot{x}^l \dot{x}^j \dot{x}^k  +  \Gamma^{i}_{jk} \Gamma^{k}_{mn}  \dot{x}^j \dot{x}^m \dot{x}^n .
	\end{split}
\label{eq:B9}
\end{equation}

\renewcommand{\theequation}{C.\arabic{equation}}
\setcounter{equation}{0}
\subsection*{\label{sec:level2} Appendix C: Tangential and Normal Components of Jerk}
When the gEUD curve is regularly embedded in the Euclidean plane $\mathbb{R}^2$ at each instant, let $\bm{T}$ and $\bm{N}$ denote the unit tangent and unit normal vectors, respectively, with the subscripts $T$ and $N$ indicating the corresponding directional components. 
\begin{equation}
\nabla_T\bm{T} = \begin{pmatrix} 0 \\  \kappa \end{pmatrix}, \, \nabla_T\bm{N} = \begin{pmatrix} -\kappa \\ 0  \end{pmatrix},
\label{eq:C1}
\end{equation}
where $\kappa$ denote the extrinsic signed curvature of the gEUD curve.  Here, the first equation represents the Frenet–Serret expression for the spatial acceleration, $\bm{A} := \nabla_{T}\bm{T}$, with $p$ chosen as the tangential direction such that $\bm{T}=d \gamma/dp$. Accordingly, the corresponding covariant jerk $\bm{J}$ is given by
\begin{equation}
\bm{J} := \nabla_{T} \bm{A} = \nabla_{T} \left( \kappa \bm{N} \right) = -\kappa^2 \bm{T} + \left( \partial_p \kappa \right) \bm{N} 
\label{eq:C2}.
\end{equation}
Therefore, the tangential and normal components of the covariant jerk are given by
\begin{equation}
\begin{pmatrix} J_T \\ J_N \end{pmatrix} 
	= \begin{pmatrix} -\kappa^2 & 0 \\ 0 & {\partial}_p \kappa \end{pmatrix}  \begin{pmatrix} \bm{T} \\ \bm{N} \end{pmatrix} ,
\label{eq:C3}
\end{equation}
For the time-dependent gEUD curve $\Omega:= \Omega(p,\tau)$ with arc-length parameter $s(p, \tau)$, we redefine the deformation velocity $v$, angular velocity $\omega$, and local stretching rate $\epsilon$ as follows:
\begin{equation}
v:= \frac{\partial \Omega}{\partial \tau}, \, \omega := \frac{1}{s^2} \left( \frac{\partial \beta}{\partial \tau} \right), \, \epsilon := \partial_\tau \log s = \beta \omega
\label{eq:C4},
\end{equation}
Furthermore, we hold $a$ fixed with respect to time and introduce the arc-length derivative operator $\partial_p = s^{-1} \partial_a$. Since the metric evolves with time, the arc-length coordinate $p = s(a,\tau)$ is also time-dependent, giving rise to noncommutativity between temporal and arc-length differentiation.
\begin{equation}
\left[ \partial_\tau, \partial_p \right] = -\epsilon \partial_p
\label{eq:C5}.
\end{equation}
Furthermore, defining the tangent angle as $\theta := \arctan\beta$, the following identity holds:
\begin{equation}
\kappa = \partial_p \theta, \; \frac{\partial \kappa}{\partial \tau} = \frac{\partial \omega}{\partial p} - \kappa \epsilon   
\label{eq:C6}.
\end{equation}
Therefore,
\begin{equation}
\frac{\partial J_N}{\partial \tau} = -\omega(\partial_p \kappa)\bm{T} + \left[ \partial_p(\partial_\tau \kappa) - \epsilon \partial_p \kappa \right] \bm{N}
\label{eq:C7}.
\end{equation}

\renewcommand{\theequation}{D.\arabic{equation}}
\setcounter{equation}{0}
\subsection*{\label{sec:level2} Appendix D: Time evolution of the metric tensor}
Let $x^i(\tau)$ denote the time-dependent local coordinates on an (n)-dimensional Riemannian manifold, and let $\xi^i(\tau)$ represent the components of a deviation vector along the corresponding trajectory. The norm of the deviation vector is then given by:
\begin{equation}
\lVert \bm{\xi} \rVert^2 = g_{ij}(x,\tau) \xi^i \xi^j 
\label{eq:D1}.
\end{equation}
Differentiating both sides with respect to $\tau$ and denoting the time derivative of the deviation vector by $\dot{\xi} := d \xi/ d \tau$, we obtain
\begin{equation}
	\begin{split}
		\frac{d \lVert \bm{\xi} \rVert^2 }{d \tau} &= \frac{dg_{ij}}{d\tau} \xi^i \xi^j + g_{ij} \frac{d \xi^i}{d \tau} \xi^j + g_{ij} \xi^i \frac{d \xi^j}{d \tau} \\
		&=  \frac{dg_{ij}}{d\tau} \xi^i \xi^j + 2g_{ij} \xi^i \dot{\xi}^j,
	\end{split}
\label{eq:D2}
\end{equation}
where the symmetry of the metric tensor, $g_{ij}=g_{ji}$, has been used. Here, using the total differential of the metric tensor, $dg_{ij} = \partial_k g_{ij} dx^k + \partial_\tau g_{ij} d \tau$, we obtain the relationship:
\begin{equation}
\frac{dg_{ij}}{d\tau} = \left( \partial_k g_{ij} \right) \dot{x}^k + \left( \partial_\tau g_{ij} \right) |_x 
\label{eq:D3},
\end{equation}
where, the subscript $x$ explicitly denotes the quantities held constant during partial differentiation. Following Eqs. (D.2) and (D.3),
\begin{equation}
\frac{1}{2}\frac{d \lVert \bm{\xi} \rVert^2}{d\tau} = g_{ij} \xi^i \dot{\xi}^j + \frac{1}{2} \left( \partial_k g_{ij} \right) \dot{x}^k \xi^i \xi^j + \frac{1}{2} \left( \partial_\tau g_{ij}\right) \xi^i \xi^j
\label{eq:D4},
\end{equation}
The first term on the right-hand side represents the variation in the components of the deviation vector, the second term accounts for the change in the metric induced by coordinate displacement, and the third term describes the explicit temporal evolution of the metric at fixed coordinates. Using the Levi–Civita connection satisfying metric compatibility that the covariant derivative of the metric tensor vanishes, $\nabla_k g_{ij}=0$,
\begin{equation}
\nabla_k g_{ij} = \partial_k g_{ij} - \Gamma^m_{ki} g_{mj} -  \Gamma^m_{kj} g_{im}  = 0.
\label{eq:D5},
\end{equation}
Multiplying both sides of this equation by $\dot{x}^{k}\xi^{i}\xi^{j}$ and 1/2, rearranging the terms, we obtain
\begin{equation}
\frac{1}{2} \left( \partial_k g_{ij} \right) \dot{x}^{k}\xi^{i}\xi^{j} = g_{ij} \xi^i \Gamma^{j}_{km} \dot{x}^k \xi^m
\label{eq:D6}.
\end{equation}
Substituting Eq. (D.6) into Eq. (D.4), we obtain
\begin{equation}
\frac{1}{2}\frac{d \lVert \bm{\xi} \rVert^2}{d\tau} = g_{ij} \xi^i \left( \dot{\xi}^j + \Gamma^j_{km} \dot{x}^k \xi^m \right )+ \frac{1}{2} \left( \partial_\tau g_{ij}\right) \xi^i \xi^j
\label{eq:D7}.
\end{equation}
The covariant derivative of the deviation vector along the trajectory is given by
\begin{equation}
\frac{\mathcal{D} \xi^j}{\mathcal{D} \tau} = \dot{\xi}^j + \Gamma^j_{km} \dot{x}^k \xi^m.
\label{eq:D8}
\end{equation}
Here, The driving force responsible for deviations from parallel transport is given by
\begin{equation}
\frac{\mathcal{D} \xi^j}{\mathcal{D} \tau} = F^j
\label{eq:D9}.
\end{equation}
From Eqs. (D.7) and (D.8), the following relation is obtained.
\begin{equation}
\frac{1}{2}\frac{d \lVert \bm{\xi} \rVert^2}{d\tau} = g_{ij} \xi^i F^j+ \frac{1}{2} \left( \partial_\tau g_{ij}\right) \xi^i \xi^j
\label{eq:D10}.
\end{equation}
Therefore,
\begin{equation}
\frac{1}{2}\frac{d \lVert \bm{\xi} \rVert^2}{d\tau} = g \left( \bm{\xi}, \bm{F} \right)+ \frac{1}{2} \left( \partial_\tau g \right) (\bm{\xi}, \bm{\xi})
\label{eq:D11}.
\end{equation}
This expression can be reformulated in terms of the metric compatibility condition. It indicates that the observed change in the norm of the deviation vector can be decomposed into contributions from its evolution under transport and the explicit temporal variation of the metric itself.

\renewcommand{\theequation}{E.\arabic{equation}}
\setcounter{equation}{0}
\subsection*{\label{sec:level2} Appendix E: Adjoint curvature operator}
For the reference gEUD curve $\gamma_0(a)=(a,\Omega(a))$, we define the slope $\beta_0$, arc-length factor $s_0$, and curvature $\kappa_0$ as follows:
\begin{equation}
\beta_0 = \frac{d \Omega_0}{da}, \, s_0 = \sqrt{1+{\beta_0}^2}, \, \kappa_0 = \frac{1}{{s_0}^3} \left( \frac{d\beta}{da} \right).
\label{eq:E1}
\end{equation}
Under the auxiliary coordinate system $(p_0,q_0)$ introduced in Eq. (A2) of the original paper, the first variation of the curvature, $\delta\kappa$ (Eq. (4.1)), associated with a vertical displacement $h=\delta\Omega$, can be expressed as follows:
\begin{equation}
\delta \kappa = \mathcal{K}_0h = \frac{1}{s_0} \left[ {\partial}^2_{p_0} - 2\kappa_0 \beta_0 {\partial}_{p_0} \right] h
\label{eq:E2}
\end{equation}
Accordingly, the curvature operator $\mathcal{K}_0$ can be defined as follows:
\begin{equation}
\mathcal{K}_0 = \frac{1}{s_0} \left[ {\partial}^2_{p_0} - 2\kappa_0 \beta_0 {\partial}_{p_0} \right].
\label{eq:E3}
\end{equation}
Here, we define the $L^2$ inner product over the interval $[p_-, p^+]$ for suitable functions $f_1, f_2$ as follows:
\begin{equation}
\langle f_1, f_2 \rangle := \int^{p_+}_{p_-} f_1(p_0) f_2(p_0) dp_0
\label{eq:E4}
\end{equation}
The formal adjoint operator $\mathcal{K}_0^*$, defined with respect to the $L^2$ inner product, is given by the following expression, which is consistent with the bending energy formulation:
\begin{equation}
\langle f, \mathcal{K}_0h \rangle_{p_0} = \langle \mathcal{K}^*_0f, h \rangle_{p_0} + C_{p_0},
\label{eq:E5}
\end{equation}
where $C_{p_0}$ denotes the boundary term. Expanding the left-hand side of Eq.(E.5), we decompose the integral into two contributions, $I_1$ and $I_2$, as follows:
\begin{equation*}
	\begin{split}
		\langle f, \mathcal{K}_0h \rangle _{p_0} &= \int_{p_-}^{p_+} {\frac{f}{s_0} \left( {\partial}^2_{p_0} - 2\kappa_0 \beta_0 {\partial}_{p_0}  \right)h} \,  dp_0 \\
		&= \int_{p_-}^{p_+} {\frac{f}{s_0} {\partial}^2_{p_0}h} \, dp_0 - 2\int_{p_-}^{p_+} {\frac{f}{s_0} \kappa_0 \beta_0 {\partial}_{p_0} h}  \, dp_0  \\
		&= I_1 + I_2
	\end{split}
\end{equation*}
By repeated integration by parts, we obtain
\begin{equation*}
	\begin{split}
		I_1 &= \left[ \frac{f}{s_0} \partial_{p_0}h - h \partial_{p_0} \left( \frac{f}{s_0} \right)  \right]_{p_-}^{p^+} +  \int_{p_-}^{p_+} {h {\partial}^2_{p_0} \left( \frac{f}{s_0} \right)} \, dp_0 \\
		I_2 &= -2\left[ \frac{\kappa_0 \beta_0 f}{s_0} h \right]_{p_-}^{p^+}  +  2\int_{p_-}^{p_+} {h {\partial}_{p_0} \left( \frac{\kappa_0 \beta_0 f}{s_0} \right) }  \, dp_0 
	\end{split}
\end{equation*}
Substituting these relations into the preceding expression, we obtain
\begin{equation*}
	\begin{split}
		\langle f, \mathcal{K}_0h \rangle _{p_0} &= 
		\int_{p_-}^{p_+} \left[ \partial_{p_0}^2 \left( \frac{f}{s_0} \right) + 2 \partial_{p_0} \left( \frac{\kappa_0 \beta_0 f}{s_0} \right)  \right] h \, dp_0 \\
		&+ \left[ \frac{f}{s_0} \partial_{p_0}h - \left\{ \partial_{p_0} \left( \frac{f}{s_0} \right) + \frac{2\kappa_0 \beta_0 f}{s_0} \right\}h \right].
	\end{split}
\end{equation*}
Therefore, with respect to the measure $dp_0$, the formal adjoint operator $\mathcal{K}_0^*$ and the boundary bilinear form $C_{p_0}[f,h]$ are obtained as follows:
\begin{equation}
	\mathcal{K}_0^* f = \left[ \partial_{p_0}^2 \left( \frac{f}{s_0} \right) + 2 \partial_{p_0} \left( \frac{\kappa_0 \beta_0 f}{s_0} \right)  \right]
\label{eq:E6}
\end{equation}
\begin{equation}
	C_{p_0}= \left[ \frac{f}{s_0} \partial_{p_0}h - \left\{ \partial_{p_0} \left( \frac{f}{s_0} \right) + \frac{2\kappa_0 \beta_0 f}{s_0} \right\}h \right]_{p_-}^{p^+}
\label{eq:E7}
\end{equation}
For a densely defined operator $\mathcal{K}_0$, imposing boundary conditions such that $C_{p_0}[f,h]=0$ eliminates the boundary contribution, allowing the formal adjoint expression to represent the Hilbert-space adjoint $\mathcal{K}_0^*$ on its appropriate domain. Under these boundary conditions, the following relation holds in the auxiliary coordinate system $(p_0,q_0)$:
\begin{equation}
	\begin{split}
	\mathcal{K}_0^* f &=  \frac{1}{s_0}\partial_{p_0}^2 f + 2\left[ \partial_{p_0} \left( \frac{1}{s_0} \right)  + \left( \frac{\kappa_0 \beta_0}{s_0} \right) \right] \partial_{p_0}f \\
	&= \left[ \partial_{p_0}^2 \left( \frac{1}{s_0} \right) + 2\partial_{p_0} \left( \frac{\kappa_0 \beta_0}{s_0} \right) \right]f
	\end{split}
\label{eq:E8}
\end{equation}
Here, we make use of the following relations:
\begin{equation*}
	\begin{split}
		\partial_{p_0} \log s_0 &= \frac{1}{s_0} \partial_{a} \log s_0 = \kappa_0 \beta_0, \\
		\partial_{p_0} \left( \frac{1}{s_0} \right) &= -\kappa_0 \beta_0 \left( \frac{1}{s_0} \right), \\
		\partial_{p_0}^2 \left( \frac{1}{s_0} \right) &= \left[ (\kappa_0 \beta_0)^2-\partial_{p_0} (\kappa_0 \beta_0) \right] \left( \frac{1}{s_0} \right) .
	\end{split}
\end{equation*}
The coefficient of the first-order derivative term, $\partial_{p_0}f$, vanishes. Consequently, the coefficient of the zeroth-order term, $f$, can be expressed as follows:
\begin{equation*}
	\begin{split}
		\partial_{p_0}^2 \left( \frac{1}{s_0} \right) &+ 2\partial_{p_0} \left( \frac{\kappa_0 \beta_0}{s_0} \right) \\
		&= \frac{(\kappa_0 \beta_0)^2 -\partial_{p_0} (\kappa_0 \beta_0)}{s_0} + \frac{2\partial_{p_0} (\kappa_0 \beta_0)-2(\kappa_0 \beta_0)^2}{s_0} \\
		&= \frac{\partial_{p_0} (\kappa_0 \beta_0)-(\kappa_0 \beta_0)^2}{s_0}.
	\end{split}
\end{equation*}
Therefore, 
\begin{equation}
	\mathcal{K}_0^* f = \frac{1}{s_0}\left[ \partial_{p_0}^2 + \partial_{p_0} \left( \kappa_0 \beta_0 \right) -\left( \kappa_0 \beta_0 \right)^2   \right] f
\label{eq:E9}
\end{equation}
Using the connection coefficient $\Gamma := \Gamma^{p_0}_{p_0 p_0} = -\kappa_0\beta_0$ associated with the auxiliary coordinate system, we finally obtain the curvature operator and its formal adjoint:
\begin{equation}
	\begin{split}
	\mathcal{K}_0 &= \frac{1}{s_0} \left[ \partial_{p_0}^2 + 2 \Gamma \partial_{p_0}  \right], \\
	\mathcal{K}_0^* &= \frac{1}{s_0} \left[ \partial_{p_0}^2 - \left( \partial_{p_0} \Gamma + {\Gamma}^2 \right)  \right] .
	\end{split}
\label{eq:E10}
\end{equation}

\renewcommand{\theequation}{F.\arabic{equation}}
\setcounter{equation}{0}
\subsection*{\label{sec:level2} Appendix F: Curvature operator in the Frenet-Serret framework}

Using the Frenet–Serret relations given in Eq. (2.5) and Eq.(2. 12), the deviation vector and its derivative with respect to arc-length $ \ell: = p_0$ can be expressed as follows:
\begin{equation}
	\bm{\xi} = {\upsilon} \bm{T} + {\hslash} \bm{N}
\label{eq:F.1}
\end{equation}
\begin{equation}
	\partial_{\ell}\bm{\xi} = \left( {\partial_{\ell} \upsilon}-\kappa_0 \hslash \right) \bm{T} +  \left(  \partial_{\ell} {\hslash} + \kappa_0 \upsilon \right)  \bm{N}
\label{eq:F.2}
\end{equation}
For a reference curve $\gamma_0$, purely tangential and normal displacements can be expressed in terms of a perturbation $\varepsilon \upsilon$ and $\varepsilon \hslash$, respectively, as follows:
\begin{equation}
	\gamma_\varepsilon = \gamma_0 + \varepsilon \left( \upsilon \bm{T}+  \hslash \bm{N} \right) .
\label{eq:F.3}
\end{equation}
Differentiating this expression with respect to the arc-length parameter yields:
\begin{equation}
	\begin{split}
		& \partial_{\ell} (\gamma_{\varepsilon}) = \left[1+ \varepsilon (\partial_{\ell} \upsilon - \kappa_0 \hslash) \right] \bm{T} 
		+ \varepsilon (\partial_{\ell} \hslash + \kappa_0 \upsilon) \bm{N}, \\
		& \implies | \partial_{\ell}( \gamma_\varepsilon )| = 1 + \varepsilon (\partial_{\ell} \upsilon-\kappa_0 \hslash) +  \mathcal{O} ({\varepsilon}^2).
	\end{split}
\label{eq:F.4}
\end{equation}
Here, we introduce $\mathcal{C}_t$ and $\mathcal{C}_n$ for notational convenience as follows:
\begin{equation}
	\begin{pmatrix} \mathcal{C}_t \\  \mathcal{C}_n \end{pmatrix} = 
	\begin{pmatrix} \partial_{\ell} && -\kappa \\ \kappa && \partial_{\ell} \end{pmatrix}  \begin{pmatrix} \upsilon \\  \hslash \end{pmatrix} =
	\begin{pmatrix}  \partial_{\ell} \upsilon - \kappa_0 \hslash \\ \kappa_0 \upsilon + \partial_{\ell} \hslash \end{pmatrix}
\label{eq:F.5}
\end{equation}
In Eq. (F.3), the square-root expression was approximated to first order in the perturbation parameter $\varepsilon$. The unit tangent vector $\bm{T}_\varepsilon$ of the deformed curve is described as:
\begin{equation}
	\begin{split}
		 \bm{T}_\varepsilon &= \frac{\partial_{\ell} (\gamma_\varepsilon)}{|\partial_{\ell} (\gamma_\varepsilon)|} \\
		 &= \frac{(1+\varepsilon \mathcal{C}_t) \bm{T} + \varepsilon \mathcal{C}_n \bm{N}}{1+\varepsilon \mathcal{C}_t} + \mathcal{O} ({\varepsilon}^2) \\
		 &= \bm{T} + \varepsilon \mathcal{C}_n \bm{N} +  \mathcal{O} ({\varepsilon}^2).
	\end{split}
\label{eq:F.6}
\end{equation}
A first-order approximation is employed in the intermediate step of the expansion of Eq. (F.5). Similarly,
\begin{equation}
	\begin{split}
		 \bm{N}_\varepsilon = \bm{N} -  \varepsilon \mathcal{C}_n \bm{T} +  \mathcal{O} ({\varepsilon}^2).
	\end{split}
\label{eq:F.7}
\end{equation}
Therefore,
\begin{equation}
	\begin{split}
		\delta \bm{T} &= \left. \frac{\partial \bm{T}_{\varepsilon}}{\partial \varepsilon} \right|_{\varepsilon = 0} =  \mathcal{C}_n \bm{N}, \\
		\delta \bm{N} &= \left. \frac{\partial \bm{N}_{\varepsilon}}{\partial \varepsilon} \right|_{\varepsilon = 0} = - \mathcal{C}_n \bm{T},
	\end{split}
\label{eq:F.8}
\end{equation}
Since the arc-length parameter changes from $\ell$ to $\ell_{\varepsilon}$ under the deformation,
\begin{equation}
	\begin{split}
	d\ell_{\varepsilon} &= |\partial_{\ell} (\gamma_{\varepsilon})| d\ell \\
	&= (1+\varepsilon \mathcal{C}_t) d\ell +  \mathcal{O} ({\varepsilon}^2) \\
	& \implies \frac{d}{d \ell_{\varepsilon}} = \frac{1}{1+\varepsilon \mathcal{C}_t} \frac{d}{d \ell} +  \mathcal{O} ({\varepsilon}^2)
	\end{split}
\label{eq:F.9}
\end{equation}
Retaining terms up to first order, we obtain:
\begin{equation}
	\partial_{\ell_{\varepsilon}} =(1- \varepsilon \mathcal{C}_t) {\partial_\ell} +  \mathcal{O} ({\varepsilon}^2).
\label{eq:F.10}
\end{equation}
Let $\kappa_{\varepsilon}$ denote the curvature of the curve after an infinitesimal deformation. By the definition of curvature, we have:
\begin{equation}
	\frac{d \bm{T}_{\varepsilon}}{d \ell_{\varepsilon}} = \kappa_{\varepsilon} \bm{N}_{\varepsilon}
\label{eq:F.11}
\end{equation}
Differentiating the deformed unit tangent vector with respect to the arc-length parameter of the deformed curve yields:
\begin{equation}
		\partial_{\ell_{\varepsilon}} \bm{T}_{\varepsilon} = (1 - \varepsilon \mathcal{C}_t) \partial_{\ell} \bm{T}_{\varepsilon} + \mathcal{O}(\varepsilon^2).
\label{eq:F.12}
\end{equation}
Expanding Eq. (F.12) using Eq. (F.6), we obtain:
\begin{equation}
	\begin{split}
		\partial_{\ell_{\varepsilon}} \bm{T}_{\varepsilon} &= (1-\varepsilon \mathcal{C}_t)
		\left[ \kappa_0 \bm{N}  + \varepsilon  (\partial_{\ell} \mathcal{C}_n) \bm{N} -  \varepsilon  \kappa_0 \mathcal{C}_n \bm{T}  \right] + \mathcal{O}(\varepsilon^2) \\
		&= \kappa_0 \bm{N} + \varepsilon  \left[ (\partial_{\ell} \mathcal{C}_n - \kappa_0 \mathcal{C}_t) \bm{N} - \kappa_0 \mathcal{C}_n \bm{T} \right]
	\end{split}	
\label{eq:F.13}
\end{equation}
Expanding the curvature and unit normal vector to first order in the perturbation parameter $\varepsilon$ and taking their product becomes:
\begin{equation}
	\begin{split}
		\kappa_{\varepsilon} \bm{N}_{\varepsilon} &= (\kappa_0 + {\varepsilon}\delta \kappa  + \mathcal{O}(\varepsilon^2) )
		( \bm{N} - \varepsilon \mathcal{C}_n \bm{T} + \mathcal{O}(\varepsilon^2)) \\
		&= \kappa_0 \bm{N} + \varepsilon \left[ \delta \kappa \bm{N} - \kappa_0 \mathcal{C}_n \bm{T} \right] +  \mathcal{O}(\varepsilon^2) 
	\end{split}	
\label{eq:F.14}
\end{equation}
Since Eqs. (F.13) and (F.14) are identities, it follows that:
\begin{equation}
	\begin{split}
		\delta \kappa &= \partial_{\ell} \mathcal{C}_n - \kappa_0 \mathcal{C}_t \\
		&= [\partial_{\ell}^2  + \kappa_0^2 ] \hslash + \upsilon \partial_{\ell} \kappa_0
	\end{split}
\label{eq:F.15}
\end{equation}
Thus, we obtain the first variation of curvature under a general deformation of the curve. Now, the curvature operator within the Frenet–Serret framework is defined as:
\begin{equation}
	\mathcal{J}_{\kappa} := [\partial_{\ell}^2 + \kappa_0^2] 
\label{eq:F.16}
\end{equation}
The equivalence between the curvature operators derived in Eqs. (E10) and (F16) can be explicitly demonstrated as follows:
\begin{equation}
	\mathcal{K}_0h = \mathcal{J}_\kappa \left( \frac{h}{s_0} \right) + \left( \frac{\beta_0 h}{s_0} \right) \partial_{\ell} \kappa_0
\label{eq:F.17}
\end{equation}

\renewcommand{\theequation}{G.\arabic{equation}}
\setcounter{equation}{0}
\subsection*{\label{sec:level2} Appendix G: Geometric reinterpretation of deformability and metric-induced stretching}

In this section, we revisit $\eta_\xi$, originally introduced as an effective bending rigidity factor in the previous study, and elucidate its underlying mathematical properties within the present theoretical framework. Let us assume that the geometric state of the gEUD curve undergoes the following transition from the pre-optimization state to the post-optimization state:
\begin{equation*}
	\left\{ \Omega_0,\beta_0,\kappa_0,s_0,\eta_0 \right\}	\longrightarrow	\left\{ \Omega_1,\beta_1,\kappa_1,s_1,\eta_1  \right\}	.
\end{equation*}
Following the original study, we characterize the mean geometric state between these two states in terms of the arithmetic averages of the curvature and slope, defined as
\begin{equation*}
	\bar{\kappa}=\frac{\kappa_0+\kappa_1}{2},
	\qquad
	\bar{\beta}=\frac{\beta_0+\beta_1}{2}.
\end{equation*}
Using Eq. (1.20), we obtain the following approximate expression:
\begin{equation}
	\begin{split}
		\eta_\xi = \frac{\exp \left( \Lambda {\bar{\kappa} \bar{\beta}} \right)}{\sqrt{1+\bar{\beta}^2}}.
	\end{split}
\label{eq:G1}
\end{equation}
Figure A3 examines the correspondence between the transport deviation ratio $\eta$ introduced in the present study and the effective bending-rigidity factor $\eta_\xi$ defined in the original study. A clear correspondence between these quantities was observed across the different optimization conditions, with both approaching unity in the high-$a$ region (Fig. A3(a)). This finding indicates that the approximate geometric factor introduced in the original mechanical analogy is qualitatively consistent with the present transport-based formulation.

Following the definition of deformability in the original study, the change in the transport deviation ratio, $\eta_1-\eta_0$ (Eq. 3.9), was evaluated in relation to the actual optimization-induced displacement $\Delta\mathrm{gEUD}$ (Figs. A3(b) and A3(d)). Pronounced changes were observed for optimization at low and intermediate values of $a_w$, whereas substantially smaller changes were observed for optimization at a high value of $a_w$.

To further characterize the contribution of the evolving metric structure, we introduce a geometrically weighted deviation ratio,
\begin{equation}
	\tilde{\eta} (a, \tau):=s(a,\tau)^2\eta(a,\tau).
\label{eq:G2}
\end{equation}

The weighting factor $s^2$ corresponds to the inverse metric component $g^{pp}$ in the auxiliary coordinate system and is also equivalent to the local density of the effective geometric moment arm, $\partial \chi/\partial p$. Thus, this representation establishes a mathematical connection between the transport deviation and the geometric scaling associated with moment transmission.

Importantly, the arc-length factor is evaluated separately for each optimization state. The resulting change in the weighted deviation ratio can therefore be decomposed as
\begin{equation}
	\tilde{\eta}_1-\tilde{\eta}_0 =s_0^2(\eta_1-\eta_0)+\eta_1(s_1^2-s_0^2).
\label{eq:G3}
\end{equation}
The first term represents the change in the transport deviation ratio weighted by the reference metric, whereas the second term explicitly accounts for the optimization-induced variation in the metric structure. Within the Frenet–Serret framework, the first variation of the arc-length factor satisfies $\delta s/s_0=\mathcal{C}_t$ (Eq. F.5). Here, $\mathcal{C}_t$ is a position-dependent infinitesimal stretching strain along the reference curve. Accordingly, the transformation from $\eta$ to $\tilde{\eta}$ incorporates a spatially nonuniform geometric correction associated with local stretching or contraction of the gEUD curve. Notably, this contribution may remain nonzero even under a curvature-preserving displacement. The first variation of the weighted deviation ratio can be expressed as:
\begin{equation}
	\frac{\delta \eta}{\eta_0} = \frac{\delta |\xi^p|}{|\xi_0^p|} - \mathcal{C}_t,
	\qquad
	\frac{\delta\tilde{\eta}}{\tilde{\eta}_0} = \frac{\delta |\xi^p|}{|\xi_0^p|} + \mathcal{C}_t.
\label{eq:G4}
\end{equation}
Therefore,
\begin{equation}
	\mathcal{C}_t = \frac{1}{2} \left( \frac{\delta\tilde{\eta}}{\tilde{\eta}_0} - \frac{\delta \eta}{\eta_0} \right).
\label{eq:G5}
\end{equation}
These relations demonstrate that the weighted deviation ratio incorporates an explicit contribution from local geometric stretching or contraction in addition to the variation in the transport deviation ratio itself.
\begin{equation}
	\delta\tilde{\eta} =s_0^2(\delta\eta+2\eta_0 \mathcal{C}_t).
\label{eq:G6}
\end{equation}
Here, we use the following relations:
\begin{equation*}
	\frac{\eta_1}{\eta_0} = \frac{|\xi_1^p|}{|\xi_0^p|} \frac{s_0}{s_1},
	\qquad
	\frac{\tilde{\eta}_1}{\tilde{\eta}_0} = \frac{|\xi_1^p|}{|\xi_0^p|} \frac{s_1}{s_0}.
\end{equation*}
Taking the logarithm of both sides and rearranging yields the following relation, which holds exactly for finite deformations without invoking any infinitesimal-deformation approximation:
\begin{equation}
	\log \frac{s_1}{s_0} = \frac{1}{2} \left(  \log \frac{\tilde{\eta_1}}{\tilde{\eta_0}} - \log \frac{\eta_1}{\eta_0} \right)
\label{eq:G7}
\end{equation}
\begin{equation}
	\log \frac{|\xi_1^p|}{|\xi_0^p|} = \frac{1}{2} \left(  \log \frac{\tilde{\eta_1}}{\tilde{\eta_0}} + \log \frac{\eta_1}{\eta_0} \right)
\label{eq:G8}
\end{equation}

As shown in Fig. A3(c), the geometrically weighted representation emphasizes the response in the low-$a$ region for optimization at $a_w=1.0$ and $6.5$. In particular, an approximately linear relationship between the weighted deviation and the actual gEUD displacement was observed over a substantial range for optimization at $a_w=1.0$, whereas nonlinear behavior remained evident for optimization at $a_w=6.5$ (Fig. A3(e)). In contrast, optimization at $a_w=15$ resulted in finite gEUD displacements despite relatively small variations in the weighted deviation ratio.

Together with the curvature variations presented in Fig. 7, these findings suggest that optimization at low and intermediate values of $a_w$ involves substantial geometric stretching and bending deformation, whereas optimization at a high value of $a_w$ is associated with relatively small variations in both geometric quantities. The latter behavior is consistent with a greater relative contribution of curvature-preserving displacement modes.

The effectiveness of $\eta_\xi$ in the original study appears to stem not from an exact description of the mechanical response itself, but rather from its ability to capture, in a reduced form, the underlying geometric structure governing that response, particularly the geometric contributions encoded in the connection coefficient $\Gamma$ and the arc-length factor $s$. More importantly, the present study provides a mathematical basis for interpreting the previously observed empirical relationship between curve deformability and actual optimization-induced gEUD changes by relating it to the effective geometric moment arm and local metric-induced stretching and contraction. This connection constitutes a central theoretical contribution of the present work. The present formulation therefore extends the original concept of deformability by explicitly incorporating metric variations, providing a complementary geometric interpretation of the weighting-point-dependent deformation response underlying the dose leverage effect.

\begin{figure}
	\centering
	\includegraphics[width=0.95\columnwidth]{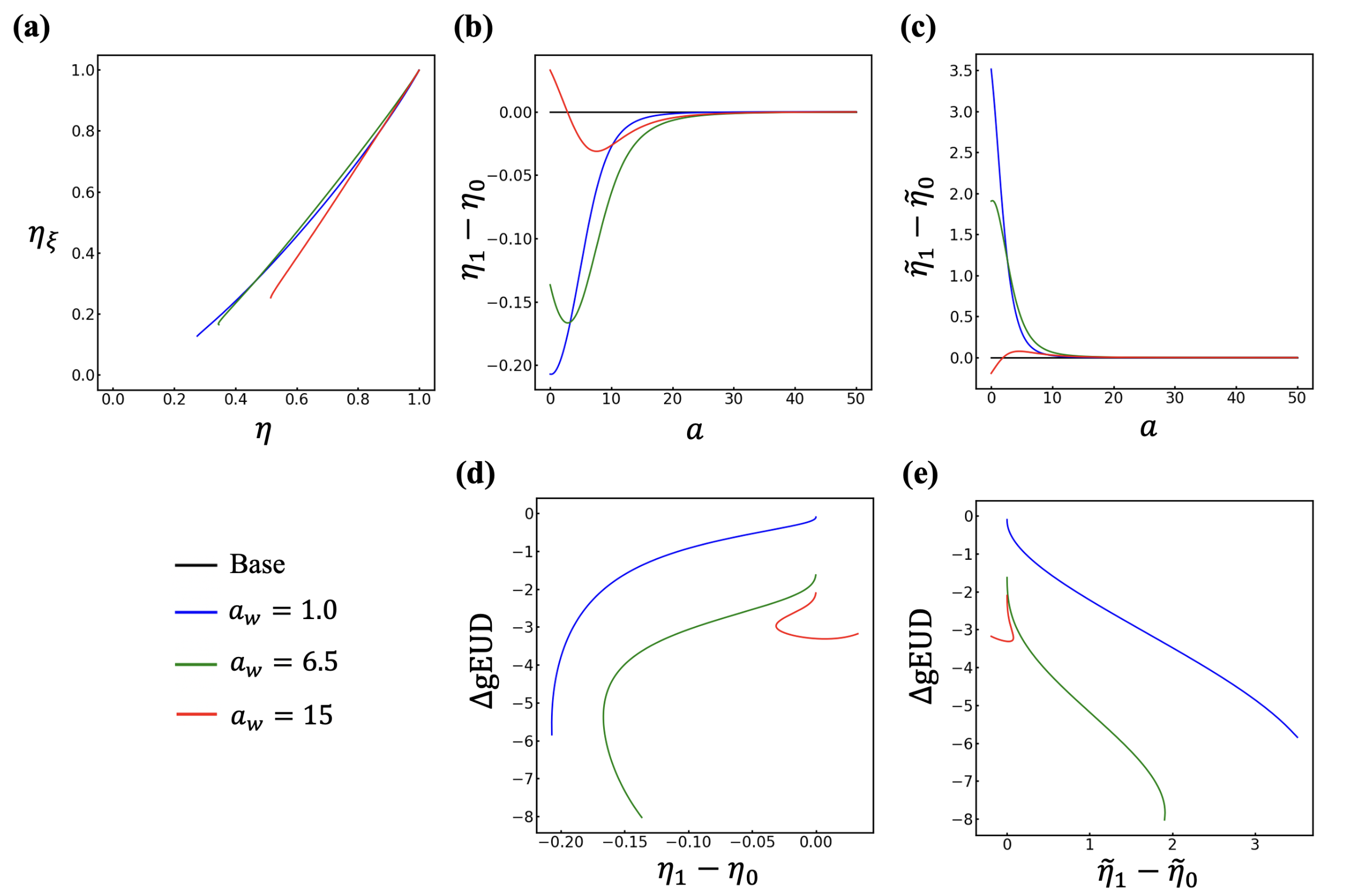}
	\caption{Comparison of the transport deviation ratio with the effective bending-rigidity factor introduced in the original study 
	and their relationship to the actual optimization-induced gEUD displacement. 
	(a) Approximately linear relationship between $\eta$ and $\eta_\xi$. 
	(b) Change in the transport deviation ratio, $\eta_1-\eta_0$. 
	(c) Change in the geometrically weighted deviation ratio, $\tilde{\eta}_1-\tilde{\eta}_0$. 
	(d) Relationship between $\Delta\mathrm{gEUD}$ and $\eta_1-\eta_0$. 
	(e) Relationship between $\Delta\mathrm{gEUD}$ and $\tilde{\eta}_1-\tilde{\eta}_0$.
	The black, blue, green, and red lines represent the reference state and 
	the optimized states obtained with optimization weighting points $a_w=1.0$, $6.5$, and $15$, respectively.}
	\label{fig:wide}
\end{figure}

\clearpage
\section*{}


\end{document}